\documentclass[amsmath,amssymb,aps,prmaterials,reprint,floatfix,superscriptaddress]{revtex4-2}

\usepackage{booktabs}
\usepackage{enumitem}
\usepackage{graphicx}
\usepackage{placeins}
\usepackage{glossaries}
\usepackage[version=4]{mhchem}
\usepackage[per-mode=symbol,separate-uncertainty=true]{siunitx}
\usepackage{hyperref}

\hypersetup{
    unicode,
    colorlinks=true,
    urlcolor=black,
    linkcolor=black,
    citecolor=black
}

\newacronym{dft}{DFT}{density-functional theory}
\newacronym{md}{MD}{molecular dynamics}
\newacronym{mlip}{MLIP}{machine-learned interatomic potential}
\newacronym{nep}{NEP}{neuroevolution potential}
\newacronym{qnep}{qNEP}{charge-aware neuroevolution potential}
\newacronym{rmse}{RMSE}{root mean square error}
\newacronym{pca}{PCA}{principal component analysis}

\makeatletter
\let\oldtheequation\theequation
\renewcommand\tagform@[1]{\maketag@@@{\ignorespaces#1\unskip\@@italiccorr}}
\renewcommand\theequation{(\oldtheequation)}
\makeatother

\DeclareSIUnit\angstrom{\text{Å}}
\DeclareSIUnit\step{\text{step}}
\DeclareSIUnit\atom{\text{atom}}

\newcommand{\hiphive}{\textsc{hiphive}}

\newcommand{\phys}{
    Department of Physics and Astronomy,
    Chalmers University of Technology,
    SE 412~96 Gothenburg, Sweden
}

\begin{document}

\title{Lone-Pair-Driven Phase Transitions in \ce{CsGeBr3}: \\ Exchange--Correlation Effects via Machine-Learned Interatomic Potentials}

\author{Priyanka Deswal}
\email{priyanka.deswal@chalmers.se}
\affiliation{\phys}

\author{Erik Fransson}
\affiliation{\phys}

\author{Ethan Berger}
\affiliation{\phys}

\author{Apinya Ngoipala}
\affiliation{\phys}

\author{Sangita Dutta}
\affiliation{\phys}

\author{Paul Erhart}
\affiliation{\phys}

\author{Julia Wiktor}
\email{julia.wiktor@chalmers.se}
\affiliation{\phys}

\date{\today}

\begin{abstract}
Ge-based halide perovskites exhibit polar distortions associated with the stereochemically active $4s^2$ lone pair of \ce{Ge^2+}, which favors displacement of Ge from the center of its octahedron.
In \ce{CsGeBr3}, the polar rhombohedral phase transforms to a cubic phase near \qty{511}{\kelvin}.
Predicting this transition is challenging because its order--disorder character with extended, slowly relaxing polar correlations requires large-scale finite-temperature simulations, and the energetics of Ge off-centering depend strongly on the exchange--correlation functional.
Here, we use large-scale molecular dynamics simulations with machine-learned interatomic potentials trained on semilocal and hybrid density-functional theory data to understand the effects of simulation protocol and exchange--correlation functional.
The simulations resolve a $P1 \rightarrow R3m \rightarrow Pm\bar{3}m$ sequence, in which octahedral tilting disappears before long-range Ge off-centering. Ge remains locally off-centered in the cubic phase, consistent with the order--disorder character of the transition.
The exchange--correlation functional produces the dominant systematic shift of the transition temperature, from approximately \qty{250}{\kelvin} with the PBE-based model to \qty{480}{\kelvin} with r$^2$SCAN50, approaching the experimental value.
This increase is accompanied by a deeper energy well for the lone-pair-induced Ge off-centering.
At fixed geometry, the energy gained by Ge off-centering increases almost fourfold from PBE to r$^2$SCAN50, even when all functionals are evaluated with the same electron density.
The description of the lone-pair-driven Ge off-centering is therefore central to predicting the finite-temperature phase behavior of \ce{CsGeBr3}.
\end{abstract}
\maketitle

\section{Introduction}

Structural phase transitions in halide perovskites are strongly influenced by their soft, anharmonic lattices, which permit large local distortions and collective dynamics.
Predicting these transitions therefore requires both an accurate description of the underlying energy landscape and sampling of collective motion on the relevant length and time scales.
Among these materials, Ge-based halide perovskites have attracted interest as Pb-free alternatives for photovoltaics \cite{green2014emergence,li2020device,li2020biological,krishnamoorthy2015lead} and for ferroelectric, light-emitting, and nonlinear-optical applications
\cite{chiara2021germanium,kuang2025theoretical,stoumpos2015hybrid,Liu2022,morana2026narrow,zhang2022ferroelectricity,Fabini2020}.
Their structural properties are strongly affected by the stereochemically active $4s^2$ lone pair of Ge$^{2+}$.
This lone pair favors displacement of Ge away from the center of its surrounding halide octahedron.
The off-centering is due to symmetry-breaking interactions between occupied states with antibonding Ge-$4s$--halide-$p$ character and unoccupied Ge-$4p$ states \cite{walsh2011stereochemistry,stoumpos2015hybrid,Zhang2026a,Fabini2020,kuang2025theoretical,eggestad2026domain}.
It has been shown that in Br perovskites, the B-site off-centering becomes more pronounced from Pb to Sn to Ge \cite{hylton2026octahedral,Fabini2016}.

In \ce{CsGeX3}, Ge off-centering produces a polar rhombohedral $R3m$ structure, with the displacement directed along a pseudocubic $\langle111\rangle$ direction, and gives rise to ferroelectric behavior \cite{Christensen1965,thiele1987kristallstrukturen,Hooper2022,Hooper2026,zhang2022ferroelectricity,eggestad2026domain}.
In \ce{CsGeBr3}, this structure transforms to cubic $Pm\bar{3}m$ near \qty{511}{\kelvin} \cite{thiele1987kristallstrukturen,tang2005new}.
The cubic symmetry refers to the average structure and does not require each Ge to occupy the center of its octahedron locally.
First-principles simulations find local Ge off-centering in the cubic phase \cite{hylton2026octahedral}, while our recent large-scale \gls{md} simulations reveal extended polar correlations that relax on nanosecond time scales \cite{fransson2026anomalous}.
Thus, the transition has a pronounced order--disorder character: long-range polar order is lost while local Ge off-centering persists.

Effective-Hamiltonian calculations show that the rhombohedral--cubic energy difference, and consequently the predicted transition temperature, depend strongly on the exchange--correlation functional \cite{kashikar2024coexistence,kashikar2026dft,townsend2024ferroelectric}.
PBE- and r$^{2}$SCAN-based models underestimate the experimental transition temperature, whereas r$^{2}$SCAN50, a hybrid functional incorporating 50\% Hartree--Fock exact exchange, gives a value close to experiment \cite{kashikar2026dft}.
Because Ge off-centering involves Ge $4s$, Ge $4p$, and Br $4p$ states, its energetics are sensitive to their electronic-structure description, to which the delocalization error in semilocal functionals may contribute \cite{morisanchez2008localization, cohen2008insights,kashikar2026dft}.
The effective-Hamiltonian models in these studies retain the ferroelectric soft mode and strain, but exclude octahedral rotations as independent degrees of freedom \cite{kashikar2026dft}.
Octahedral rotations are, however, soft in halide perovskites, so that tilt fluctuations can alter how polar order is lost on heating \cite{ngoipala2026competingoctahedraltiltingbsite,hylton2026octahedral}.
Fully atomistic \gls{md} with \glspl{mlip} allows both polar displacements and octahedral rotations to evolve without restricting the dynamics to a prescribed set of modes, while accessing the length and time scales required to describe collective structural disorder \cite{fan2021neuroevolution,fransson2023phase}.
Beyond reproducing the functional dependence of the transition temperature, it remains to be established whether different functionals predict substantially different polar distortions or assign different stabilization energies to essentially the same distortion.

Here, we investigate the structural phase behavior of \ce{CsGeBr3} using \gls{dft} and large-scale \gls{md} with \glspl{qnep} trained on \gls{dft} data obtained using the PBE, r$^{2}$SCAN, r$^{2}$SCAN0, and r$^{2}$SCAN50 functionals.
To enable a systematic comparison of four exchange--correlation functionals, including computationally demanding hybrids, we develop \glspl{mlip} using compact training sets selected by \gls{pca} and active learning.
We then map the low-energy structural landscape and phase sequence on heating, separating functional dependence from system-size and heating-rate effects.
On heating, the tilted low-temperature structure first loses its tilting and then its long-range polar order, while Ge remains locally off-centered.
Within the r$^{2}$SCAN family, increasing the fraction of exact exchange raises the $R3m\rightarrow Pm\bar{3}m$ transition temperature toward the experimental value and deepens the off-centering energy well.
At fixed geometry, the differences in off-centering energy between the functionals remain nearly unchanged when all functionals are evaluated with the orbitals from a PBE calculation. This indicates that the functional sensitivity arises mainly from the energy each functional assigns to a given polar distortion, rather than from changes in the orbitals.

\section{Methods}
\label{sec:methods}

\subsection{Density functional theory}
\gls{dft} calculations were performed using the Vienna \textit{ab initio} simulation package (\textsc{vasp}) \cite{kresse1996efficient}.
We employed PBE \cite{perdew1996generalized}, r$^2$SCAN \cite{furness2020accurate}, which describes the lattice dynamics of group-IV solids including Ge more accurately than PBE \cite{haxhijaj2026lattice}, and hybrid r$^2$SCAN-based functionals with 25\% (r$^2$SCAN0) or 50\% (r$^2$SCAN50) exact exchange \cite{bursch2022dispersion}.
For all functionals, we used the projector-augmented-wave (PAW) method with a plane-wave cutoff of \qty{520}{\electronvolt} \cite{blochl1994projector,kresse1999ultrasoft}.
Unless stated otherwise, Gaussian smearing with a width of \qty{0.1}{\electronvolt} was applied to the electronic occupations, and the electronic self-consistency cycle was converged to \qty{e-5}{\electronvolt}.
Brillouin-zone integrations were performed using automatically generated $k$-point meshes with a spacing of \qty{0.18}{\per\angstrom}.
Hybrid-functional calculations were performed using the periodic hybrid-functional implementation in \textsc{vasp} \cite{marsman2008hybrid}.
Reference energies, atomic forces, and virials for the \glspl{mlip} were obtained from \gls{dft} single-point calculations of the selected configurations without relaxation.
For the r$^2$SCAN0 and r$^2$SCAN50 training data, a coarser spacing of \qty{0.25}{\per\angstrom} was used to reduce the computational cost.
Structural relaxations, of both atomic positions and cell parameters, were performed only for the \qty{0}{\kelvin} structure comparisons (\autoref{tab:phase_energies} and Table~S1 of the Supplemental Material \cite{SM}), until the residual forces were below \qty{0.01}{\electronvolt\per\angstrom}.

\subsection{Machine-learned interatomic potentials}
\Glspl{mlip} were constructed using the \gls{nep} framework \cite{fan2021neuroevolution,song2024general} implemented in \textsc{gpumd} version 4.8 \cite{fan2022gpumd}.
For PBE$_{\mathrm{full}}$, we trained both a standard \gls{nep} model and a charge-aware \gls{qnep} model using the same reference data; the \gls{qnep} model includes environment-dependent atomic charges and long-range electrostatic interactions \cite{fan2026qnep}. For the comparison between exchange--correlation functionals, we used \gls{qnep} models.

Radial and angular descriptor cutoffs of \qty{8}{\angstrom} and \qty{4}{\angstrom}, respectively, were used.
The \gls{qnep} models use \texttt{charge\_mode 1} as implemented in \textsc{gpumd}, in which the long-range electrostatic interactions are evaluated with real-space, reciprocal-space, and self-energy contributions \cite{fan2026qnep}.
The loss term for the total charge of each structure was weighted by $\lambda_q=0.1$.
All models include the Ziegler--Biersack--Littmark (ZBL) screened nuclear-repulsion potential \cite{biersack1982stopping,fan2022gpumd} at short interatomic distances, with an outer cutoff of \qty{2.5}{\angstrom}; for each pair of elements, the outer cutoff is the smaller of this value and 0.7 times the sum of their covalent radii (\texttt{use\_typewise\_cutoff\_zbl 0.7}). The models were trained using the separable natural evolution strategy \cite{fan2021neuroevolution} for 300{,}000 generations with a batch size of 100{,}000, so that all training structures were used in every generation.
All other training hyperparameters were kept at the default values of \textsc{gpumd} version 4.8.

The PBE$_{\mathrm{full}}$ models were trained using 849 structures.
The reference database was built starting from a few candidate structures spanning the cubic ($Pm\bar{3}m$), monoclinic ($Cm$-A, $Cm$-B, $P2_1$), orthorhombic ($Pnma$), rhombohedral ($R3m$), and tetragonal ($I4/mcm$, $P4mm$, $P4/mbm$) phases, each relaxed with PBE using \textsc{vasp}.
The supercells were isotropically expanded and compressed to 0.85--1.10 times their relaxed volumes, and atomic positions were randomly displaced using Monte Carlo rattling with a standard deviation of \qty{0.04}{\angstrom} in \hiphive{} \cite{eriksson2019hiphive}.
A first-generation \gls{nep} model was trained on this initial database and used to drive \gls{md} simulations to sample new configurations, which were evaluated with single-point \gls{dft} and added to the database for the next training generation.
This active-learning procedure was repeated for five generations, producing the final 849-structure database.

The final PBE$_{\mathrm{full}}$ \gls{qnep} model reproduces the \gls{dft} reference data with \glspl{rmse} of \qty{1.2}{\milli\electronvolt\per\atom} for energies and \qty{42}{\milli\electronvolt\per\angstrom} for forces, with similar accuracy for the \gls{nep} model (Fig.~S1 of the Supplemental Material).

For the comparison between exchange--correlation functionals, compact training sets of 90 (50+40) structures were used, as described in \autoref{sec:pca}.

\subsection{Principal component analysis}
\label{sec:pca}
Reference calculations for the full 849-structure data set are prohibitively expensive with hybrid functionals.
We therefore used principal component analysis (\gls{pca}) to select a reduced, structurally diverse training set of a size suitable for calculations with hybrid functionals.
Atomic descriptors were first summed to obtain the global descriptors of each structure.
\gls{pca} was subsequently performed on the normalized global descriptors using the implementation available in scikit-learn \cite{scikit-learn,lindgren2024calorine}.
The first two principal components, which together account for 91\% of the variance, were used for the selection.
\begin{figure}[htbp]
    \centering
    \includegraphics{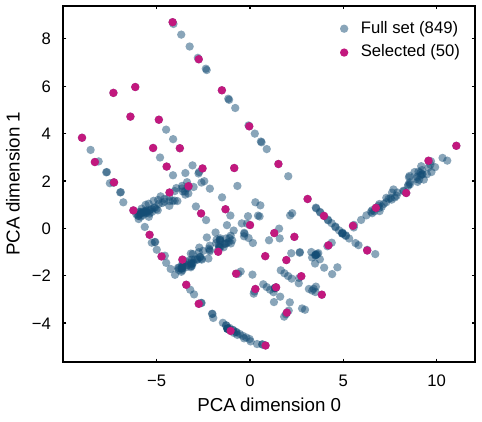}
    \caption{Representation of the principal component space. The selected subset consists of 50 configurations sampled from the initial dataset of 849 configurations.}
    \label{fig:PCA}
\end{figure}
To obtain a structurally diverse training subset, configurations were selected iteratively in the space of the first two principal components.
At each iteration $n$, the similarity $S_i^{(n)}$ of structure $i$ to the previously selected data was evaluated using a Gaussian kernel of the form
\begin{align}
S_i^{(n)} =
\sum_{j\in T}
\exp\left(
-n \left|\mathbf{p}_i-\mathbf{p}_j\right|^2
\right),
\end{align}
where $T$ denotes the already selected data set and $\mathbf{p}_i$ is the two-dimensional principal-component vector of structure $i$.
The structure with the lowest similarity $S_i^{(n)}$ was added to $T$, thereby preferentially sampling regions of the \gls{pca} space that were poorly represented by the existing subset.
This procedure was repeated until the target number of configurations was reached.
\autoref{fig:PCA} illustrates the resulting selection of 50 configurations from the initial data set of 849 configurations.

The 50 \gls{pca}-selected configurations span the structural diversity of the full data set and provide a common starting point for all functionals.
However, they do not guarantee stable \gls{md} simulations: during heating, a model trained on this subset can encounter configurations that are not represented in its training data.
In addition, models based on different exchange--correlation functionals may favor and visit different regions of the configuration space.
We therefore added a functional-specific active-learning step, in which each initial model is used to drive heating simulations towards such unexplored regions, and configurations from these regions are added to its training set.

For each functional, an initial \gls{nep} model was trained on the 50 \gls{pca}-selected configurations, with \gls{dft} reference data calculated using that functional, and used for heating simulations starting from the cubic $Pm\bar{3}m$, monoclinic $Cm$, rhombohedral $R3m$, and tetragonal $P4/mbm$ structures.
Five independent NPT trajectories were run for each starting structure between 20 and \qty{620}{\kelvin} using $2\times10^{6}$ steps and a timestep of \qty{5}{\femto\second}.
From these trajectories, 40 additional configurations were selected from high-temperature regions which were poorly described by the initial model, giving a separate 50+40 training set for each functional.

The resulting models reproduce the \gls{dft} energy difference between the relaxed $R3m$ and $Pm\bar{3}m$ structures to within \qty{3.6}{\milli\electronvolt\per\atom} for all four functionals (Sec.~I of the Supplemental Material).

\subsection{Molecular dynamics}
\label{sec:md}
\Gls{md} simulations were performed using \textsc{gpumd} \cite{fan2022gpumd, XuBuPan25} with a timestep of \qty{5}{\femto\second}.
All structure handling and the interface to \textsc{gpumd} were managed using ASE \cite{hjorth2017atomic} and \textsc{calorine} \cite{lindgren2024calorine}, while OVITO \cite{stukowski2010visualization} was used for visualization and analysis of the simulation trajectories.
The simulations were carried out in the NPT ensemble at zero pressure using the stochastic velocity-rescaling thermostat \cite{bussi2007canonical} and the stochastic cell-rescaling barostat \cite{bernetti2020pressure}.
The production heating simulations used a 20,480-atom supercell ($8\times8\times8$ repetition of the 40-atom $P1$ cell), heated from \qtyrange{10}{600}{\kelvin} at a rate of approximately \qty{2}{\kelvin\per\nano\second}. The $R3m\rightarrow Pm\bar{3}m$ transition temperature was determined from the mean lattice angle, smoothed with a Hamming window. The transition was identified when the deviation from \qty{90}{\degree} decreased to \qty{5}{\percent} of its average between 200 and \qty{210}{\kelvin}. The $P1\rightarrow R3m$ temperature in \autoref{fig:functional_dependence}(b) was determined similarly from the lattice-angle anisotropy $|\alpha-\beta|$, relative to its average between 20 and \qty{30}{\kelvin}.

The system-size dependence was examined at a fixed heating rate of \qty{11.8}{\kelvin\per\nano\second} using supercells containing approximately 10,000 to 240,000 atoms.
The heating-rate dependence was examined for rates between 1.5 and \qty{59}{\kelvin\per\nano\second} using a fixed system size of 20,480 atoms.
We also performed heating simulations starting from the different low-energy structures obtained from the \qty{0}{\kelvin} calculations.
The same production conditions were used for the comparison between the different exchange--correlation functionals.
Cooling simulations were started from the cubic phase.
The phase transitions were further characterized using two local order parameters of each GeBr$_6$ octahedron.
The octahedral tilt angle $\theta$ was calculated from the Br positions following Ref.~\cite{wiktor2023tilting}, while the Ge off-centering $d$ was defined as the displacement of Ge from the centroid of its six nearest Br atoms, as in Ref.~\cite{fransson2026magesn}. Both quantities were evaluated along the supercell axes, with the axis of largest distortion in the lowest-temperature snapshot used for analysis.

\section{Results}
\subsection{Phase stability at 0 K}
To map the low-energy structural landscape of \ce{CsGeBr3}, we generated 61 structures from symmetry-adapted combinations of Ge off-centering and octahedral tilting \cite{stokes2002grouptheory}, and relaxed them using PBE.
The relaxed structures were characterized by their relative energies, space-group symmetries, and combined tilt--displacement patterns.
Details of the structure generation and analysis are provided in Sec.~II of the Supplemental Material, and the relative energies of all structures are listed in Table~S1 of the Supplemental Material.

With PBE, several distorted structures, including \(P1\), \(Cc\), \(Pc\), \(Cm\), and \(R3m\), are nearly degenerate, all lying within approximately \qty{0.4}{\milli\electronvolt\per\atom} of each other (Table~S1 of the Supplemental Material).
Previous studies have proposed different low-temperature structures combining octahedral tilting and Ge off-centering, such as $Cc$ from hybrid-\gls{dft} calculations \cite{baskurt2026exploring} and a ferroelectric $Cc$ phase in Ge-rich \ce{CsGe_{1-x}Sn_xBr3} \cite{ngoipala2026competingoctahedraltiltingbsite}, while pair-distribution-function analysis describes the local structure of \ce{CsGeBr3} equally well in $R3m$ and monoclinic $Cm$ \cite{morana2026narrow}.
The near-degeneracy found here suggests that such differences can arise from small changes in the computational setup.
We characterize the distortions using the notation introduced by Stokes \textit{et al.} and Glazer \cite{stokes2002grouptheory,glazer1972classification}, in which the letters denote the three pseudocubic axes, repeated letters indicate symmetry-equivalent axes, the superscripts \(+\), \(-\), and \(0\) denote in-phase, out-of-phase, and absent octahedral tilting, respectively, and the subscripts \(+\), \(-\), and \(0\) denote positive, negative, and vanishing components of the Ge displacement along the corresponding axis.

The \(P1\) and \(Cc\) structures both contain Ge off-centering together with octahedral tilting, with distortion patterns \(a^-_+b^-_+c^-_+\) and \(a^-_+b^-_+b^-_+\), respectively.
By comparison, the \(R3m\) structure corresponds to \(a^0_+a^0_+a^0_+\): Ge is displaced along the pseudocubic \([111]\) direction, but no octahedral tilting is present.
The principal structural difference between the tilted \(P1\)/\(Cc\) structures and the experimentally observed room-temperature \(R3m\) phase \cite{thiele1987kristallstrukturen} is therefore the presence of additional out-of-phase octahedral tilting.

The high-symmetry cubic \(Pm\bar{3}m\) phase corresponds to \(a^0_0a^0_0a^0_0\) and lies \qty{15.76}{\milli\electronvolt\per\atom} above this group of nearly degenerate distorted structures at \qty{0}{\kelvin}.
This high energy is not unique to the cubic phase.
Across all 61 structures, the energy is set mainly by the number of pseudocubic axes along which Ge is displaced: structures with Ge displaced along three, two, one, and no axes (i.e., along $[111]$, $[110]$, $[100]$, or not at all, by about \qty{0.2}{\angstrom} per axis in each case) lie about 0, 4, 10, and \qty{16}{\milli\electronvolt\per\atom} above the lowest-energy structure, respectively, largely independent of their tilt pattern (Table~S1 of the Supplemental Material).
The structures without Ge off-centering all lie within \qty{0.16}{\milli\electronvolt\per\atom} of the cubic structure, so octahedral tilting alone provides little energetic stabilization (Fig.~S2 of the Supplemental Material), consistent with mode energy landscapes of cubic \ce{CsGeBr3}, in which the ferroelectric mode forms a deep double well whereas the tilt modes are stable or only marginally unstable \cite{ngoipala2026competingoctahedraltiltingbsite}.
This indicates that Ge off-centering, associated with the stereochemically active Ge\(^{2+}\) lone pair, is the dominant distortion in \ce{CsGeBr3}, rather than octahedral tilting.

Since many distorted structures are nearly degenerate, their energetic ordering can depend on the exchange--correlation functional.
We therefore selected the \(P1\), \(Cc\), \(Pc\), \(Cm\), \(R3m\), and cubic \(Pm\bar{3}m\) structures and independently relaxed them using r\(^{2}\)SCAN, r\(^{2}\)SCAN0, and r\(^{2}\)SCAN50 in addition to PBE.
For all four functionals, the distorted structures remain within approximately \qty{1}{\milli\electronvolt\per\atom} of one another, while their energetic ordering changes between functionals.
In contrast, the energy of the cubic phase relative to the lowest-energy distorted structure increases strongly with the functional, from \qty{15.76}{\milli\electronvolt\per\atom} for PBE to \qty{20.80}{\milli\electronvolt\per\atom} for r\(^{2}\)SCAN, \qty{30.78}{\milli\electronvolt\per\atom} for r\(^{2}\)SCAN0, and \qty{40.86}{\milli\electronvolt\per\atom} for r\(^{2}\)SCAN50 (\autoref{tab:phase_energies}). The choice of functional therefore mainly changes how strongly the off-centered structures are stabilized relative to the cubic phase, rather than which tilt pattern is lowest in energy.
Because this stabilization is dominated by Ge off-centering, which is driven by the stereochemically active Ge $4s^2$ lone pair, the functionals likely differ mainly in how they describe the lone pair, as examined in \autoref{sec:functional_dependence}.

\begin{table}[htbp]
\caption{
Relative energies of selected \ce{CsGeBr3} structures calculated using different exchange--correlation functionals. For each functional, the minimum energy among the structures considered is taken as the reference.
Energies are given in \unit{\milli\electronvolt\per\atom}. The PBE energies are taken from the 61-structure set (Table~S1 of the Supplemental Material).
}
\label{tab:phase_energies}

\begingroup
\renewcommand{\arraystretch}{1.5}
\setlength{\tabcolsep}{3pt}

\resizebox{\columnwidth}{!}{%
\begin{tabular}{lcrrrr}
\toprule
Structure &
\shortstack{Tilt--displacement\\pattern} &
PBE & r$^2$SCAN & r$^2$SCAN0 & r$^2$SCAN50 \\
\midrule
$P1$ & $a^{-}_{+}b^{-}_{+}c^{-}_{+}$ & \textbf{0.000} & 0.222 & \textbf{0.000} & \textbf{0.000} \\
$Cc$ & $a^{-}_{+}b^{-}_{+}b^{-}_{+}$ & 0.086 & 0.292 & 0.081 & 0.022 \\
$Pc$ & $a^{-}_{-}a^{-}_{+}c^{+}_{+}$ & 0.271 & 0.243 & 0.144 & 0.273 \\
$Cm$ & $a^{+}_{+}a^{+}_{+}c^{0}_{+}$ & 0.370 & 0.176 & 0.475 & 0.934 \\
$R3m$ & $a^{0}_{+}a^{0}_{+}a^{0}_{+}$ & 0.203 & \textbf{0.000} & 0.210 & 0.966 \\
$Pm\bar{3}m$ & $a^{0}_{0}a^{0}_{0}a^{0}_{0}$ & 15.759 & 20.803 & 30.782 & 40.858 \\
\bottomrule
\end{tabular}%
}
\endgroup
\end{table}
\FloatBarrier

\subsection{Temperature-dependent phase transitions}

We next study the temperature-dependent phase behavior of \ce{CsGeBr3} using heating and cooling \gls{md} simulations based on the $\mathrm{PBE}_{\mathrm{full}}$ \gls{nep} and \gls{qnep} models.

\begin{figure*}[t]
    \centering
    \includegraphics[width=1\textwidth]{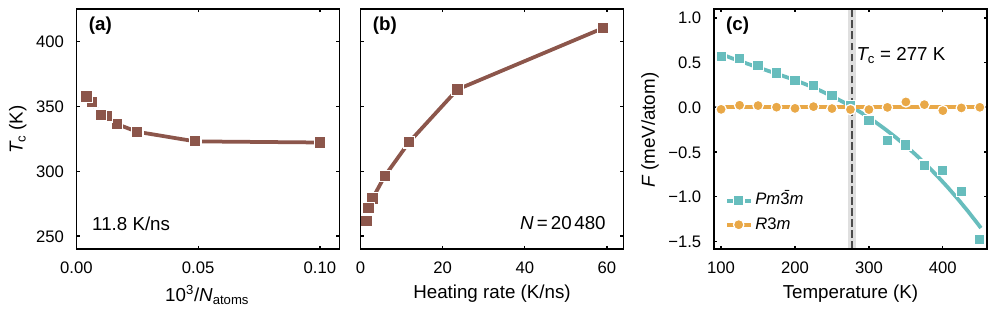}
    \caption{
    Dependence of the phase-transition temperature of \ce{CsGeBr3} on the molecular-dynamics simulation protocol and its thermodynamic determination, all obtained with the PBE$_{\mathrm{full}}$ \gls{qnep} model.
    (a) Transition temperature, $T_c$, obtained from heating simulations as a function of system size (number of atoms = 10,000, 20,480, 40,000, 60,000, 80,000, 100,000, 160,000, and 240,000) at a fixed heating rate of \qty{11.8}{\kelvin\per\nano\second}.
    (b) Transition temperature as a function of heating rate (\qtylist{59;23.6;11.8;5.9;2.95;1.97;1.48}{\kelvin\per\nano\second}) at a fixed system size of 20,480 atoms.
    The unsmoothed lattice-angle traces underlying (a,b) are shown in Fig.~S3 of the Supplemental Material.
    (c) Free energy per atom of the cubic $Pm\bar{3}m$ (squares) and rhombohedral $R3m$ (circles) phases of \ce{CsGeBr3} from thermodynamic integration (Sec.~III of the Supplemental Material), shown relative to the $R3m$ phase.
    The dashed vertical line shows the crossing of the two fits at $T_\mathrm{c} = \qty{277}{\kelvin}$.
    }
    \label{fig:convergence}
\end{figure*}

To assess the robustness of the predicted transitions, we examined how system size, heating rate, and starting structure affect the transition temperature from rhombohedral $R3m$ to cubic $Pm\bar{3}m$.
At a fixed heating rate of \qty{11.8}{\kelvin\per\nano\second}, increasing the system size from approximately 10,000 to 240,000 atoms shifts the transition to higher temperatures, from \qty{322}{\kelvin} to \qty{358}{\kelvin} [\autoref{fig:convergence}(a)], without reaching a clear plateau over the investigated size range.
At a fixed system size of 20,480 atoms, reducing the heating rate from \qty{59}{\kelvin\per\nano\second} to \qty{1.5}{\kelvin\per\nano\second} lowers the transition temperature from \qty{410}{\kelvin} to \qty{262}{\kelvin} [\autoref{fig:convergence}(b) and Fig.~S3 of the Supplemental Material], with a weaker but still appreciable dependence at the slowest rates.
These two effects shift the transition temperature in opposite directions. A finite system size lowers it, whereas a finite heating rate raises it, because when the system is heated faster than it can disorder, the ordered low-temperature phase persists above the equilibrium transition temperature.
The slow convergence with both parameters reflects the extended and slowly relaxing polar correlations in \ce{CsGeBr3}, in which the Ge displacements form polar chains that can span tens of nanometers and relax on nanosecond time scales \cite{fransson2026anomalous}.
Fully converging both would therefore require simulation beyond what is currently feasible on the \gls{md} length and time-scale.
Instead, we selected a combination of system size and heating rate for which the two effects approximately compensate, and verified this choice independently with a free-energy calculation, which does not depend on the heating rate.

The free energies of the $R3m$ and $Pm\bar{3}m$ phases cross at \qty{277}{\kelvin} [\autoref{fig:convergence}(c)].
For an $8\times8\times8$ repetition of the 40-atom $P1$ cell (20,480 atoms) and a heating rate of approximately \qty{2}{\kelvin\per\nano\second}, the heating simulation gives a transition at \qty{270}{\kelvin}, within \qty{7}{\kelvin} of the free-energy value, confirming that the size and rate effects largely cancel for this combination.
The starting structure has only a small effect: heating simulations starting from the nearly degenerate low-energy structures obtained from the \qty{0}{\kelvin} calculations give transition temperatures between \qty{266}{\kelvin} and \qty{270}{\kelvin} (Fig.~S4 of the Supplemental Material).
We therefore use this heating protocol, starting from the $P1$ structure, for the comparison between the \gls{qnep} models trained using different functionals.

\begin{figure*}[t]
    \centering
    \includegraphics[width=1\textwidth]{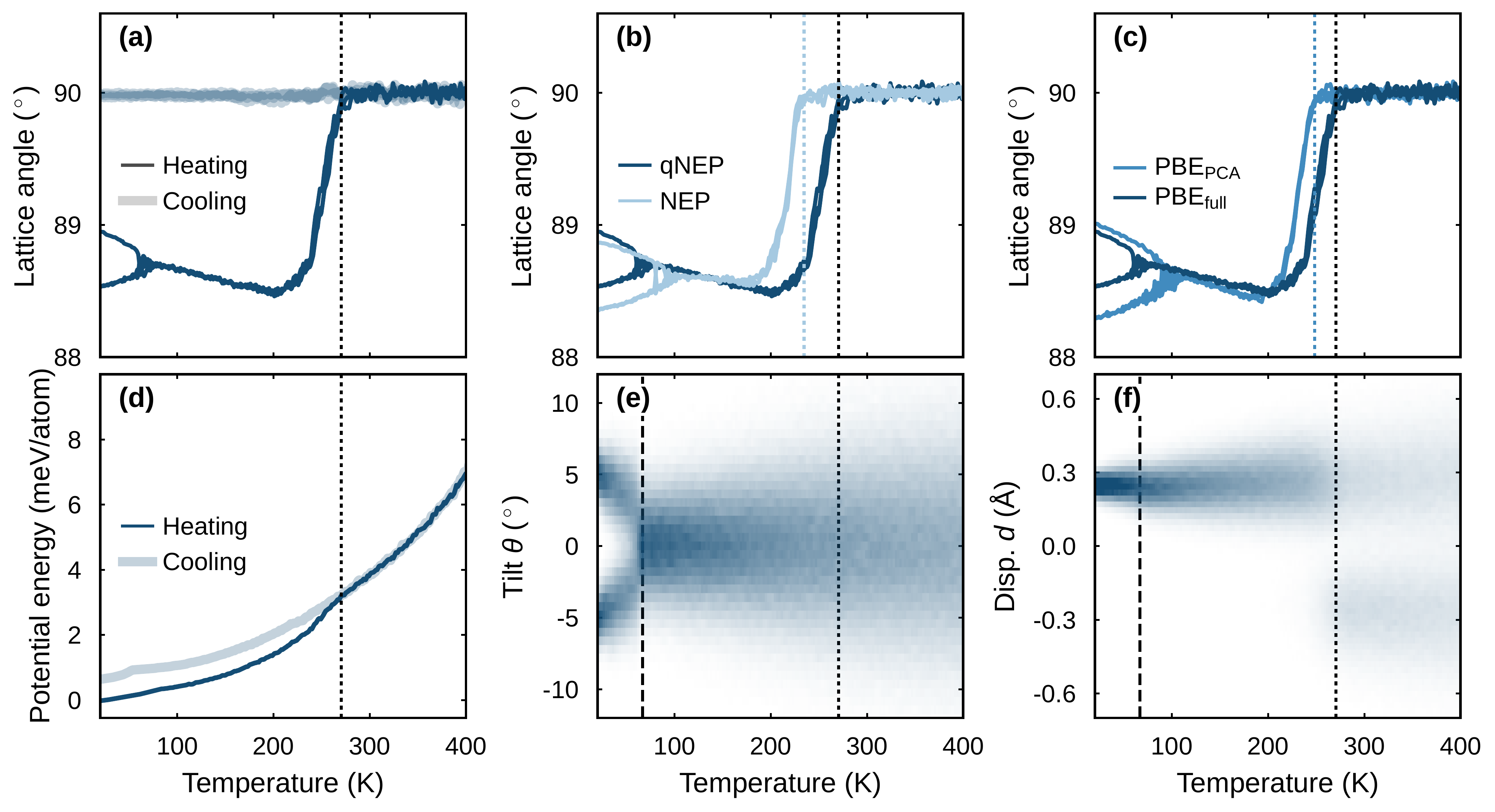}
    \caption{
    Validation of the \gls{pca}-reduced training set and decomposition of the PBE$_{\mathrm{full}}$ phase transition.
    (a) Lattice angles during heating (thin lines) and cooling (thick, transparent lines) simulations for PBE$_{\mathrm{full}}$-\gls{qnep}.
    (b) Lattice angles during heating simulations comparing \gls{nep} and \gls{qnep}, both trained on the full 849-structure PBE dataset.
    (c) Lattice angle during heating for PBE$_{\mathrm{full}}$-\gls{qnep} compared with PBE$_{\mathrm{PCA}}$-\gls{qnep}.
    (d) Potential energy per atom during heating and cooling for PBE$_{\mathrm{full}}$-\gls{qnep}, $U/N - E_0 - \tfrac{3}{2}k_\mathrm{B}T$, relative to the static energy $E_0$ of the starting structure and with the harmonic contribution subtracted.
    (e) Octahedral tilt angle $\theta$ and (f) Ge off-centering displacement $d$ during heating for PBE$_{\mathrm{full}}$-\gls{qnep}, shown as probability distributions over all GeBr$_6$ octahedra at each temperature.
Black dotted lines mark the $R3m\rightarrow Pm\bar{3}m$ transition of PBE$_{\mathrm{full}}$-\gls{qnep} (\qty{270}{\kelvin}) in all panels; colored dotted lines in (b) and (c) mark this transition for the \gls{nep} and PBE$_{\mathrm{PCA}}$-\gls{qnep} models. In (e,f), the dashed line marks the $P1\rightarrow R3m$ transition, where the two tilt branches in (e) merge.}
    \label{fig:pbe_pca}
\end{figure*}

The lattice angles and potential energy as a function of temperature during heating and cooling simulations using the PBE$_{\mathrm{full}}$ \gls{qnep} model are shown in \autoref{fig:pbe_pca}(a,d), while the corresponding octahedral tilt and Ge off-centering during heating are shown in \autoref{fig:pbe_pca}(e,f).
Starting from the $P1$ structure, the \gls{qnep} heating simulations show a transition at about \qty{65}{\kelvin} to the rhombohedral $R3m$ phase.
At this transition, the lattice angles become nearly equal and the octahedral tilting disappears, while the Ge off-centering remains ordered.
At higher temperature, the Ge off-centering loses its long-range ordering and the lattice angles approach $90^{\circ}$, showing the transition to cubic $Pm\bar{3}m$ at \qty{270}{\kelvin}.
Above the transition, the Ge displacements remain finite locally but lose their long-range order [\autoref{fig:pbe_pca}(f) and Fig.~S5 of the Supplemental Material], so that the transition corresponds to a loss of order among locally displaced Ge atoms rather than a recentering of Ge, consistent with its order--disorder character \cite{hylton2026octahedral,fransson2026anomalous}, as already inferred from Raman spectra of the cubic phase \cite{thiele1987kristallstrukturen}.
Thus, the \gls{qnep} heating simulation gives the sequence $P1 \rightarrow R3m \rightarrow Pm\bar{3}m$, with transitions at about \qty{65}{\kelvin} and \qty{270}{\kelvin}.
The $P1 \rightarrow R3m$ transition has not been observed experimentally: $R3m$ describes the local structure of \ce{CsGeBr3} down to \qty{90}{\kelvin} \cite{morana2026narrow}.
Since the tilted structures are nearly degenerate with $R3m$ (\autoref{tab:phase_energies}), this transition may be suppressed by nuclear quantum effects, which are not included in our simulations.
The \gls{nep} model gives the same sequence with a lower transition temperature of \qty{235}{\kelvin} [\autoref{fig:pbe_pca}(b)]; we use the \gls{qnep} models in the following. The same sequence is found for PBE$_{\mathrm{PCA}}$ (Fig.~S6 of the Supplemental Material). The lattice constant at room temperature is about \qty{5}{\percent} larger than experiment, owing partly to the overestimated PBE volume and partly to a larger thermal expansion (Fig.~S7 of the Supplemental Material).

On cooling from the cubic phase, the system remains trapped in a metastable state, the lattice angles remain close to $90^{\circ}$, and it does not transform back to the lower-temperature $R3m$ and $P1$ phases within the simulated timescale.
This is consistent with the slow collective dynamics of the Ge displacements: ordering on cooling requires the alignment of extended polar chains, which relax on nanosecond time scales \cite{fransson2026anomalous}.
Its potential energy stays higher than that of the heating simulations [\autoref{fig:pbe_pca}(d)], consistent with the system remaining trapped in a metastable cubic state.
On cooling, no tilt order or long-range polar order develops, while the Ge atoms remain locally off-centered (Fig.~S8 of the Supplemental Material).

The PBE$_{\mathrm{full}}$ simulations reproduce the experimentally observed $R3m \rightarrow Pm\bar{3}m$ transition, but at \qty{270}{\kelvin}, well below the experimental value of \qty{511}{\kelvin} \cite{thiele1987kristallstrukturen,tang2005new}.
Since the energy separation between the distorted structures and the cubic phase increases with the fraction of exact exchange (\autoref{tab:phase_energies}), we next examine how the transition temperature depends on the exchange--correlation functional, using large-scale atomistic \gls{md} simulations with \glspl{mlip} trained on reference data from each functional rather than an effective Hamiltonian \cite{kashikar2026dft}.

\subsection{Reduced training set for hybrid functionals}
\label{sec:pca_results}
The PBE$_{\mathrm{full}}$ models were trained on 849 structures.
Reference calculations for the complete data set are computationally expensive with r$^2$SCAN and even more so with the hybrid functionals.
The models used for the comparison between functionals were therefore trained on reduced, functional-specific sets of 90 structures (\autoref{sec:pca}).
Each set consists of 50 configurations selected from the PBE data set by \gls{pca} and 40 configurations added by active learning.
This reduces the number of reference calculations by approximately one order of magnitude.
We first assess whether such a reduced training set reproduces the phase behavior obtained with the full PBE data set.

Heating simulations with PBE$_{\mathrm{PCA}}$ reproduce the same $P1 \rightarrow R3m \rightarrow Pm\bar{3}m$ sequence obtained with PBE$_{\mathrm{full}}$ (Fig.~S6 of the Supplemental Material).
\autoref{fig:pbe_pca}(c) shows that the $R3m \rightarrow Pm\bar{3}m$ transition occurs at \qty{248}{\kelvin} for PBE$_{\mathrm{PCA}}$, compared with \qty{270}{\kelvin} for PBE$_{\mathrm{full}}$.
Thus, reducing the training set from 849 to 90 structures lowers the transition temperature by \qty{22}{\kelvin}, while retaining the same phase sequence.

To assess the variation associated with model training, we repeated the training independently five times using the same reference data for each data set.
The resulting transition temperatures span \qtyrange{263}{296}{\kelvin} for PBE$_{\mathrm{full}}$ and \qtyrange{236}{264}{\kelvin} for PBE$_{\mathrm{PCA}}$ (Fig.~S9 and Table~S2 of the Supplemental Material), with mean values of \qty{278}{\kelvin} and \qty{250}{\kelvin}, respectively.
The two distributions overlap only marginally, showing that the reduced training set systematically lowers the transition temperature by about \qty{28}{\kelvin}.
This shift is comparable to the system-size dependence, but much smaller than the heating-rate dependence and the difference of more than \qty{200}{\kelvin} between functionals discussed below.
Moreover, since the same reduced-training-set protocol is used for all functionals, a similar offset can be expected for each of them, so that it should not affect the trend between functionals.

These results show that a potential describing the finite-temperature phase behavior can be obtained from about 90 reference calculations, at the cost of a moderate systematic shift in the transition temperature.
This requires a training set that spans the relevant configuration space, completed by a short, model-specific active-learning step.
The combination of descriptor-based selection from an existing data set computed with a cheaper method and targeted active learning is not specific to \ce{CsGeBr3}.
It offers a general route to hybrid-functional-level potentials for systems in which large hybrid-functional data sets are too costly to compute.

\subsection{Functional dependence of the transition temperature}
\label{sec:functional_dependence}
\begin{figure*}[t]
    \centering
    \includegraphics[width=1\textwidth]{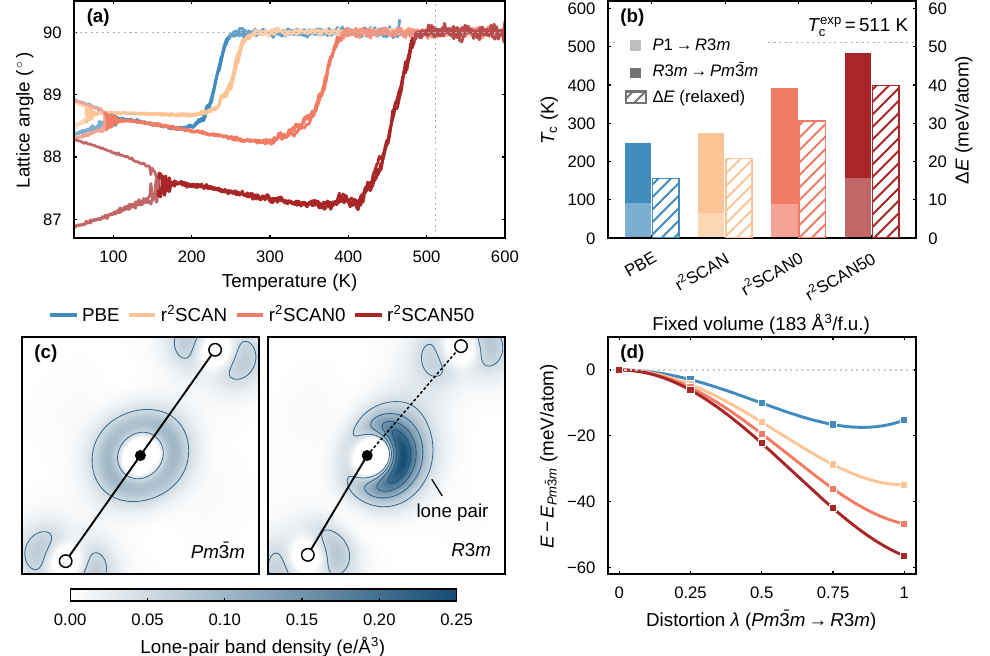}
    \caption{Functional dependence of the phase transition in \ce{CsGeBr3} and its electronic origin.
    (a) Lattice angles during heating simulations with the \gls{pca}-trained \gls{qnep} models for PBE, r$^2$SCAN, r$^2$SCAN0, and r$^2$SCAN50 reference data.
    (b) Transition temperatures from these simulations (solid bars, left axis; lighter segments: $P1\rightarrow R3m$, darker segments: $R3m\rightarrow Pm\bar{3}m$) and energy of the cubic phase relative to $R3m$, $\Delta E$ from \autoref{tab:phase_energies} (hatched bars, right axis).
    The dotted lines mark the experimental transition temperature, $T_c=\qty{511}{\kelvin}$.
    (c) Density of the highest occupied band (Ge 4$s$--Br 4$p$ antibonding, r$^2$SCAN50) in a plane containing Ge (filled circle), Br (open circles), and the polar $[111]$ axis, for the $Pm\bar{3}m$ and $R3m$ structures; solid and dashed lines mark the short and long Ge--Br bonds.
    In $R3m$, this band forms the stereochemically active lone pair.
    (d) Energy along a linear path from $Pm\bar{3}m$ ($\lambda=0$) to the r$^2$SCAN-relaxed $R3m$ structure ($\lambda=1$) at its volume of \qty{183.2}{\cubic\angstrom} per formula unit, with the rhombohedral cell shape interpolated together with the atomic positions, evaluated with each functional for identical structures; lines are polynomial fits. The Ge off-centering is \qty{0.38}{\angstrom} at $\lambda=1$. The end point is the energy gained at fixed volume; $\Delta E$ in (b) additionally includes the contraction of the cubic phase to its own equilibrium volume.}
    \label{fig:functional_dependence}
\end{figure*}

We next performed heating simulations using \glspl{qnep} trained on r$^2$SCAN, r$^2$SCAN0, and r$^2$SCAN50 reference data.
\autoref{fig:functional_dependence}(a) shows the lattice angles as a function of temperature along the corresponding heating runs.
For r$^2$SCAN$_{\mathrm{PCA}}$, the $R3m \rightarrow Pm\bar{3}m$ transition occurs at \qty{276}{\kelvin}, close to the PBE$_{\mathrm{PCA}}$ result of \qty{248}{\kelvin}.
Increasing the fraction of exact exchange shifts the transition to substantially higher temperatures, with r$^2$SCAN0$_{\mathrm{PCA}}$ and r$^2$SCAN50$_{\mathrm{PCA}}$ giving transition temperatures of \qty{391}{\kelvin} and \qty{484}{\kelvin}, respectively [\autoref{fig:functional_dependence}(b) and \autoref{tab:tc_functionals}].
The hybrid functionals thus bring the calculated transition temperature closer to the experimental value of approximately \qty{511}{\kelvin}. If the reduced training set lowers the transition temperature by a similar amount as for PBE (\autoref{sec:pca_results}), a model trained on a full r$^2$SCAN50 data set may give a slightly higher value. For all four functionals, the low-temperature $P1$ structure first transforms to $R3m$, at about 90, 65, 90, and \qty{160}{\kelvin} for PBE, r$^2$SCAN, r$^2$SCAN0 and r$^2$SCAN50, respectively [lighter bars in \autoref{fig:functional_dependence}(b)].

\begin{table}[htbp]
\centering
\caption{
    $R3m \rightarrow Pm\bar{3}m$ transition temperatures obtained from \gls{qnep} heating simulations for the different exchange--correlation functionals.
    The experimental transition temperature is included for comparison.
    }
\label{tab:tc_functionals}

\small
\setlength{\tabcolsep}{7pt}
\renewcommand{\arraystretch}{1.15}

\begin{tabular}{lc}
\toprule
Functional & $T_c$ (K) \\
\midrule
PBE$_{\mathrm{full}}$        & 270 \\
\cmidrule(lr){1-2}
PBE$_{\mathrm{PCA}}$         & 248 \\
r$^2$SCAN$_{\mathrm{PCA}}$   & 276 \\
r$^2$SCAN0$_{\mathrm{PCA}}$  & 391 \\
r$^2$SCAN50$_{\mathrm{PCA}}$ & 484 \\
\cmidrule(lr){1-2}
Experiment & 511 \cite{thiele1987kristallstrukturen} \\
\bottomrule
\end{tabular}
\end{table}

The increase in transition temperature follows the increasing energy separation $\Delta E$ between the $R3m$ and $Pm\bar{3}m$ phases [\autoref{fig:functional_dependence}(b) and \autoref{tab:phase_energies}].
Thus, a larger energetic separation between the rhombohedral and cubic phases is strongly correlated with a higher $R3m \rightarrow Pm\bar{3}m$ transition temperature.

The correlation between $T_c$ and the relative phase energies points to the energetic description of Ge off-centering as the origin of the functional sensitivity.
Consistently, the cubic phase is stable against octahedral tilting alone for all four functionals (Fig.~S2 of the Supplemental Material), so the functional sensitivity is specific to the polar Ge off-centering; tilting lowers the energy only in combination with it.

Since Ge off-centering is driven by the stereochemically active Ge $4s^2$ lone pair, we next examine how the functionals describe it. To visualize the lone pair, we calculated the r$^2$SCAN50 charge density of the highest occupied band, which has antibonding Ge 4$s$--Br 4$p$ character [\autoref{fig:functional_dependence}(c)].
In the cubic phase this density is distributed symmetrically around Ge, whereas in the $R3m$ phase it forms a lobe on the side of Ge opposite to the three short Ge--Br bonds. Delocalization error in semilocal functionals can affect either the electron distribution or the energy assigned to it \cite{kim2013understanding}.
To separate these effects, we first evaluated all four functionals for identical structures along a linear path from the cubic to the r$^2$SCAN-relaxed $R3m$ structure at fixed volume, without relaxing the atomic positions or the cell [\autoref{fig:functional_dependence}(d) and Sec.~VII of the Supplemental Material].
At identical geometry, the energy gained at the $R3m$ structure increases from \qty{15}{\milli\electronvolt\per\atom} for PBE to 35, 47, and \qty{56}{\milli\electronvolt\per\atom} for r$^2$SCAN, r$^2$SCAN0, and r$^2$SCAN50, demonstrating that the functional dependence largely originates from the electronic-structure description rather than from differences in the relaxed geometry.
We then evaluated r$^2$SCAN, r$^2$SCAN0, and r$^2$SCAN50 using the PBE orbitals instead of their own, which changes the energy gain by at most 5\% (Sec.~VII of the Supplemental Material), showing that the differences between functionals are functional-driven rather than density-driven \cite{kim2013understanding}.
This is consistent with an important role of delocalization error in semilocal functionals \cite{morisanchez2008localization,cohen2008insights,kim2013understanding}.
These path energies exceed the relaxed energy differences $\Delta E$ [\autoref{fig:functional_dependence}(b)], even for r$^2$SCAN, whose relaxed $R3m$ structure is the end point, because the cubic structure on the path is held at the $R3m$ volume, about 8\% larger than the relaxed r$^2$SCAN cubic volume (Fig.~S10 of the Supplemental Material).
In the fully relaxed $R3m$ structures, the Ge displacement is nearly the same for all four functionals, \qtyrange{0.38}{0.39}{\angstrom} (Sec.~VI of the Supplemental Material), so the functionals differ mainly in the energy gained by a given distortion rather than in the distortion itself.

This trend is consistent with the lone-pair mechanism: off-centering allows the occupied antibonding Ge 4$s$--Br 4$p$ states to mix with empty Ge 4$p$ states \cite{walsh2011stereochemistry,waghmare2003first,Fabini2020}, and the highest occupied state at $\Gamma$ indeed acquires Ge 4$p$ character in $R3m$, which is absent in the cubic phase (Sec.~VI of the Supplemental Material).
The lower transition temperatures obtained with non-hybrid functionals were similarly attributed to the description of the Ge lone pair by Kashikar \textit{et al.} \cite{kashikar2026dft}.
Together, these results provide a microscopic explanation for the increasing $R3m$--$Pm\bar{3}m$ energy separation and the corresponding increase in the transition temperature.

\section{Conclusion}

We have studied the structural phase behavior of \ce{CsGeBr3} with \gls{dft} and large-scale \gls{md} based on \glspl{mlip} trained on four exchange--correlation functionals.
At \qty{0}{\kelvin}, several polar structures with and without octahedral tilting are nearly degenerate, and Ge off-centering provides the dominant energy gain rather than tilting.
At finite temperature, the tilted $P1$ structure first loses its tilting and transforms to an $R3m$ phase between about 65 and \qty{160}{\kelvin}, depending on the functional.
At higher temperature, the long-range order of the Ge displacements is lost and the average structure becomes cubic, while Ge remains locally off-centered.
This sequence connects the calculated tilted low-energy structures with the experimentally observed rhombohedral phase.

The predicted transition temperature depends on the simulation protocol, because finite system size and finite heating rate shift it in opposite directions.
For the protocol used here, the two effects largely cancel, and the heating simulation agrees with the free-energy crossing to within \qty{7}{\kelvin}.
Compact training sets of 90 structures, selected by \gls{pca} and extended by active learning, reproduce the phase sequence with a systematic shift of about \qty{28}{\kelvin} and make hybrid-functional potentials affordable.

The exchange--correlation functional has the largest effect on the transition temperature.
The $R3m \rightarrow Pm\bar{3}m$ transition temperature increases from \qty{248}{\kelvin} for PBE to \qty{484}{\kelvin} for r$^2$SCAN50, close to the experimental value of \qty{511}{\kelvin}.
This increase follows the stabilization of the Ge off-centering: the polar energy well deepens with exact exchange, whereas octahedral tilting alone provides little stabilization.
At fixed geometry, all functionals describe nearly the same electronic rearrangement upon Ge off-centering but assign increasingly large energy gains to it.
Predictive simulations of Ge-based halide perovskites therefore require a functional that describes the energetics of the stereochemically active lone pair, and data-efficient training makes such hybrid-functional simulations feasible.
Nuclear quantum effects, not included here, may further modify the balance between the nearly degenerate low-temperature structures.

\section*{Data availability}
The data supporting this study will be made openly available via Zenodo upon publication.

\begin{acknowledgments}
We acknowledge funding from the Swedish Foundation for Strategic Research through a Future Research Leader programme (FFL21-0129), the European Research Council (ERC Starting Grant no. 101162195), and the Knut and Alice Wallenberg Foundation (Nos.~2023.0032 and 2024.0042). The computations were enabled by resources provided by the National Academic Infrastructure for Supercomputing in Sweden (NAISS), partially funded by the Swedish Research Council through grant agreement no. 2022-06725, and by the Berzelius resource provided by the Knut and Alice Wallenberg Foundation at the National Supercomputer Centre (NSC).

The authors used AI tools (Claude and ChatGPT) during the preparation of this manuscript for assistance with writing and language improvements.
All scientific content, interpretation, and final wording were reviewed and approved by the authors.
\end{acknowledgments}

\nocite{togo2024spglib,FreAstde16}
\bibliography{references}

\end{document}

\title{Supplemental Material:\\ Lone-Pair-Driven Phase Transitions in \ce{CsGeBr3}: Exchange--Correlation Effects via Machine-Learned Interatomic Potentials}

\date{\today}

\author{Priyanka Deswal}
\email{priyanka.deswal@chalmers.se}
\affiliation{\phys}

\author{Erik Fransson}
\affiliation{\phys}

\author{Ethan Berger}
\affiliation{\phys}

\author{Apinya Ngoipala}
\affiliation{\phys}

\author{Sangita Dutta}
\affiliation{\phys}

\author{Paul Erhart}
\affiliation{\phys}

\author{Julia Wiktor}
\email{julia.wiktor@chalmers.se}
\affiliation{\phys}

\maketitle

\section{Training and validation of the potentials}\label{sec:potentials_si}

\subsection{NEP and qNEP training accuracy}

\begin{figure}[!htbp]
    \centering
    \includegraphics[width=0.8\textwidth]{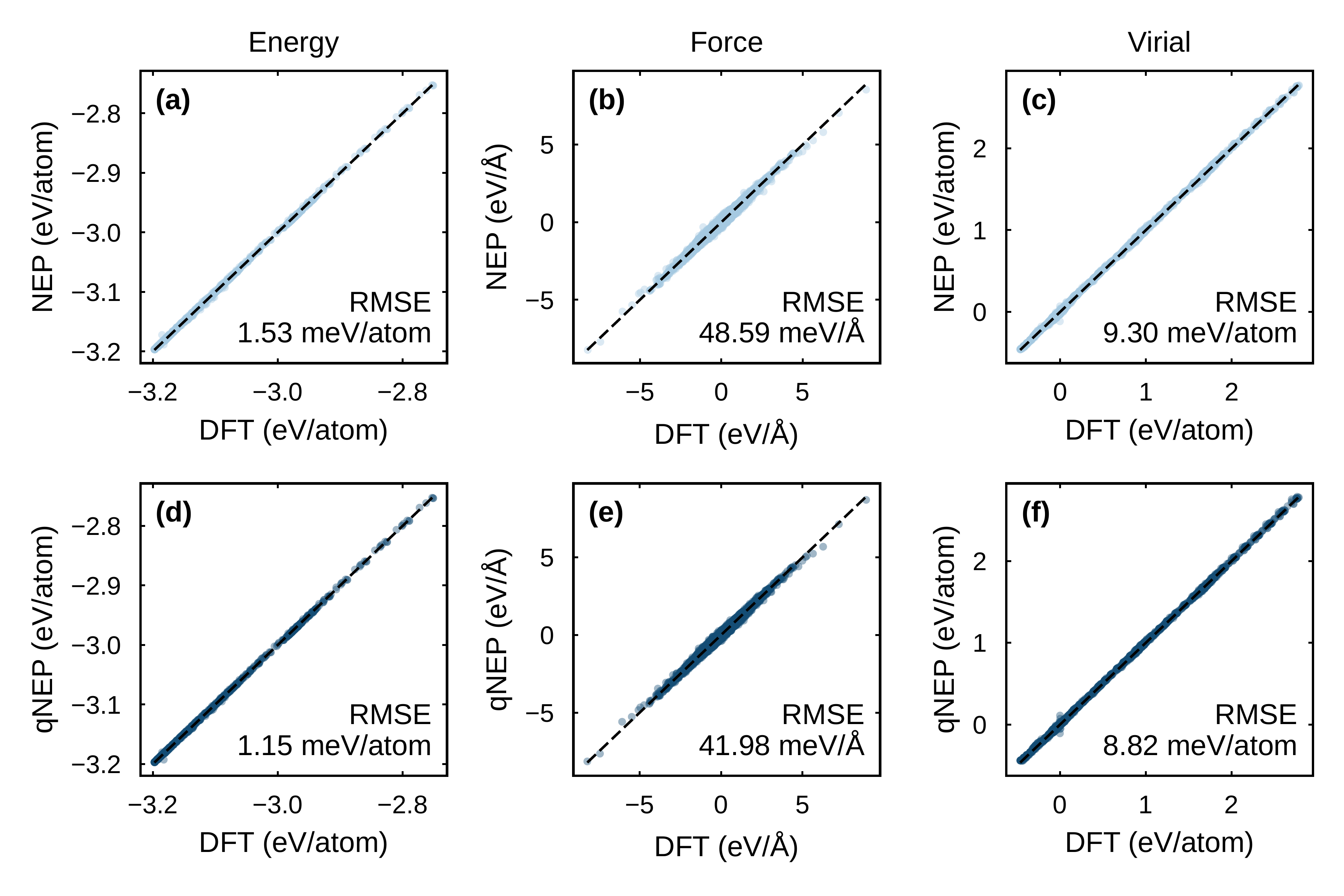}
    \caption{Parity plots comparing predicted and reference (a--c) energies, forces, and virials for the \gls{nep} model, and (d--f) energies, forces, and virials for the \gls{qnep} model, both trained on the 849-structure $\mathrm{PBE}_{\mathrm{full}}$ data set.}
    \label{fig:nep_qnep_parity}
\end{figure}

The accuracy of the final $\mathrm{PBE}_{\mathrm{full}}$ \gls{nep} and \gls{qnep} models was evaluated from the \glspl{rmse} of the energies, forces, and virials with respect to the \gls{dft} reference data, shown as parity plots in \autoref{fig:nep_qnep_parity}.
The \gls{nep} model gives \glspl{rmse} of \qty{1.53}{\milli\electronvolt\per\atom} (energy), \qty{48.6}{\milli\electronvolt\per\angstrom} (force), and \qty{9.30}{\milli\electronvolt\per\atom} (virial); the \gls{qnep} model gives \qty{1.15}{\milli\electronvolt\per\atom}, \qty{42.0}{\milli\electronvolt\per\angstrom}, and \qty{8.82}{\milli\electronvolt\per\atom}, respectively.
Both models reproduce the \gls{dft} reference data closely, with \gls{qnep} showing marginally lower errors across all three quantities.
For the \gls{pca}-trained \gls{qnep} models of the four functionals, the energy of the \gls{dft}-relaxed $R3m$ structure relative to $Pm\bar{3}m$ evaluated with each model ($-14.1$, $-17.7$, $-27.0$, and \qty{-40.8}{\milli\electronvolt\per\atom} for PBE, r$^2$SCAN, r$^2$SCAN0, and r$^2$SCAN50) agrees with the corresponding \gls{dft} values of Table~I of the main text ($-15.6$, $-20.8$, $-30.6$, and \qty{-39.9}{\milli\electronvolt\per\atom}) to within \qty{3.6}{\milli\electronvolt\per\atom}.

\FloatBarrier

\subsection{Stability of the cubic phase against octahedral tilting}

\begin{figure}[!htbp]
    \centering
    \includegraphics[width=0.7\textwidth]{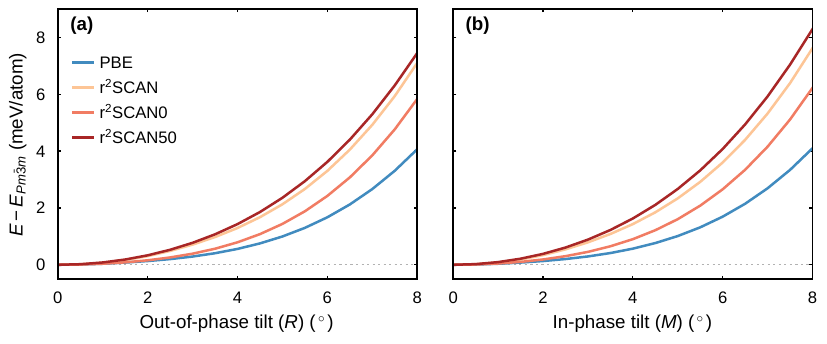}
    \caption{Energy of cubic \ce{CsGeBr3} as a function of (a) the out-of-phase ($R$) and (b) the in-phase ($M$) octahedral tilt angle about one pseudocubic axis, for the \gls{pca}-trained \gls{qnep} models of PBE, r$^2$SCAN, r$^2$SCAN0, and r$^2$SCAN50, relative to the cubic structure at each model's equilibrium lattice parameter, with the cell fixed.}
    \label{fig:frozen-mode}
\end{figure}

To test whether octahedral tilting is itself an instability of the cubic phase, we computed the energy of cubic \ce{CsGeBr3} as a function of the out-of-phase ($R$-point) and in-phase ($M$-point) tilt angle about one pseudocubic axis with the \gls{pca}-trained \gls{qnep} models, using the tilt modes of the basis used to generate the structures in \autoref{sec:generate_61structures}, at each model's equilibrium lattice parameter and with the cell fixed (\autoref{fig:frozen-mode}).
For all four functionals, both tilts raise the energy, by 1.7--\qty{4.1}{\milli\electronvolt\per\atom} at \qty{6}{\degree}, with no monotonic dependence on the fraction of exact exchange.
The cubic phase is therefore stable against tilting alone, consistent with the tilt-only structures in \autoref{tab:S1}, which relax back to nearly cubic. Phonon-based mode energy landscapes of cubic \ce{CsGeBr3} likewise show that tilting alone gives at most a very shallow energy minimum, much weaker than the Ge off-centering \cite{ngoipala2026competingoctahedraltiltingbsite}.
The tilts in the low-temperature $P1$ and $Cc$ structures are thus induced by the Ge off-centering rather than driven by a tilt instability, which explains why the tilt order is lost well below $T_c$ on heating [Fig.~3(e) of the main text] and why the functional dependence of $T_c$ arises from the polar off-centering.

\FloatBarrier

\section{Generation of symmetry-distinct structures}
\label{sec:generate_61structures}

To explore the structural energy landscape of \ce{CsGeBr3}, we generated candidate structures following the group-theoretical enumeration of Stokes \textit{et al.} \cite{stokes2002grouptheory}, which combines octahedral tilting with polar B-site displacements.
The resulting 61 structures
comprise the cubic parent, 14 structures with tilting only, 6 with polar Ge displacements only, and 40 combining both distortions.

We use the modified Glazer notation of Stokes \textit{et al.} \cite{stokes2002grouptheory,glazer1972classification}.
The three letters refer to the pseudocubic $x$, $y$, and $z$ axes, with repeated letters indicating symmetry-equivalent axes.
Superscripts $+$, $-$, and $0$ denote in-phase, out-of-phase, and no octahedral tilting, respectively, while subscripts indicate the direction of Ge displacement.

The structures were generated using \ase{} \cite{hjorth2017atomic} in 40-atom $2\times2\times2$ supercells of the cubic perovskite ($a_0=\qty{5.75}{\angstrom}$), which accommodate all in-phase ($M$-point, $M_3^+$) and out-of-phase ($R$-point, $R_4^+$) tilts as well as the polar zone-center ($\Gamma_4^-$) distortion.
The initial amplitudes were chosen to preserve the target symmetries.

All structures were relaxed with PBE, with atomic positions, cell shape, and volume
optimized.
Each relaxation was restarted once from the relaxed structure to remove the basis-set (Pulay) error caused by the change in cell volume.
Space groups of the generated and
relaxed structures were determined with \spglib{} \cite{togo2024spglib} using a positional tolerance of \qty{e-2}{\angstrom}.
The tilt sense and angle about each axis were obtained by projecting the atomic displacements relative to the cubic parent onto the $M$- and $R$-point tilt modes used to construct the structures, and the sign of the Ge displacement by projecting onto the $\Gamma$-point polar modes.
The notation and space group of the initial and relaxed structures, together with the octahedral tilt angles, Ge displacements, and energies relative to the lowest-energy structure, are summarized in \autoref{tab:S1}.

\ifdefined\tabSbox\else\newsavebox{\tabSbox}\fi
\begin{table}[p]
\centering
\scriptsize
\setlength{\tabcolsep}{3pt}
\renewcommand{\arraystretch}{0.9}
\caption{Initial and PBE-relaxed structures of \ce{CsGeBr3}, sorted by energy relative to the lowest-energy structure ($\Delta E$). Tilt systems are given in the modified Glazer notation of Stokes \textit{et al.}~\cite{stokes2002grouptheory} (superscripts: octahedral tilt; subscripts: Ge displacement), and space groups were determined with a tolerance of \qty{e-2}{\angstrom}. Tilt angles ($M$: in-phase; $R$: out-of-phase) about and Ge displacements ($\Gamma$) along the pseudocubic axes $x$, $y$, $z$ refer to the relaxed structures. Where the relaxed structure differs from the initial one only by an axis permutation, the initial notation is kept.}
\label{tab:S1}
\sbox{\tabSbox}{%
\begin{tabular}{r ll ll rrr rrr rrr r}
\toprule
 & \multicolumn{2}{c}{Initial} & \multicolumn{2}{c}{Relaxed} & \multicolumn{3}{c}{$M$ ($^\circ$)} & \multicolumn{3}{c}{$R$ ($^\circ$)} & \multicolumn{3}{c}{$\Gamma$ (\AA)} & $\Delta E$ \\
\cmidrule(lr){2-3}\cmidrule(lr){4-5}\cmidrule(lr){6-8}\cmidrule(lr){9-11}\cmidrule(lr){12-14}
\# & Notation & Space group & Notation & Space group & $x$ & $y$ & $z$ & $x$ & $y$ & $z$ & $x$ & $y$ & $z$ & (meV/atom) \\
\midrule
0 & $a^{-}_{+}b^{-}_{+}c^{-}_{+}$ & $P1$ (1) & $a^{-}_{+}b^{-}_{+}c^{-}_{+}$ & $P1$ (1) & 0.00 & 0.00 & 0.00 & 5.41 & 3.41 & 1.61 & 0.199 & 0.197 & 0.200 & 0.000 \\
1 & $a^{-}_{+}a^{-}_{+}a^{-}_{+}$ & $Cc$ (9) & $a^{-}_{+}b^{-}_{+}b^{-}_{+}$ & $Cc$ (9) & 0.00 & 0.00 & 0.00 & 4.90 & 3.74 & 3.74 & 0.205 & 0.190 & 0.190 & 0.086 \\
2 & $a^{-}_{+}a^{-}_{+}c^{-}_{+}$ & $P1$ (1) & $a^{-}_{+}b^{-}_{+}c^{-}_{+}$ & $P1$ (1) & 0.00 & 0.00 & 0.00 & 5.05 & 4.50 & 2.69 & 0.204 & 0.192 & 0.194 & 0.087 \\
3 & $a^{-}_{+}a^{-}_{-}c^{-}_{0}$ & $Cc$ (9) & $a^{-}_{+}a^{-}_{-}c^{-}_{+}$ & $Cc$ (9) & 0.00 & 0.00 & 0.00 & 3.75 & 3.75 & 3.32 & 0.184 & -0.184 & 0.175 & 0.160 \\
4 & $a^{-}_{+}a^{-}_{-}c^{0}_{+}$ & $Cc$ (9) & $a^{-}_{+}a^{-}_{-}c^{-}_{+}$ & $Cc$ (9) & 0.00 & 0.00 & 0.00 & 3.24 & 3.24 & 2.25 & 0.182 & -0.182 & 0.194 & 0.163 \\
5 & $a^{0}_{+}a^{0}_{+}c^{0}_{+}$ & $Cm$ (8) & $a^{0}_{+}a^{0}_{+}a^{0}_{+}$ & $R3m$ (160) & 0.00 & 0.00 & 0.00 & 0.00 & 0.00 & 0.00 & 0.182 & 0.182 & 0.188 & 0.192 \\
6 & $a^{0}_{+}a^{0}_{+}a^{0}_{+}$ & $R3m$ (160) & $a^{0}_{+}a^{0}_{+}a^{0}_{+}$ & $R3m$ (160) & 0.00 & 0.00 & 0.00 & 0.00 & 0.00 & 0.00 & 0.182 & 0.182 & 0.182 & 0.203 \\
7 & $a^{0}_{+}b^{0}_{+}c^{0}_{+}$ & $P1$ (1) & $a^{0}_{+}a^{0}_{+}a^{0}_{+}$ & $R3m$ (160) & 0.00 & 0.00 & 0.00 & 0.00 & 0.00 & 0.00 & 0.182 & 0.189 & 0.195 & 0.210 \\
8 & $a^{-}_{-}a^{-}_{+}c^{+}_{+}$ & $Pc$ (7) & $a^{-}_{-}a^{-}_{+}c^{+}_{+}$$^{\dagger}$ & $Pc$ (7) & 0.00 & 0.00 & 2.98 & 3.42 & 3.42 & -1.66 & -0.184 & 0.184 & 0.194 & 0.271 \\
9 & $a^{+}_{+}a^{+}_{+}a^{+}_{+}$ & $R3$ (146) & $a^{+}_{+}a^{+}_{+}a^{+}_{+}$ & $R3$ (146) & 2.43 & 2.43 & 2.43 & 0.00 & 0.00 & 0.00 & 0.180 & 0.180 & 0.180 & 0.285 \\
10 & $a^{+}_{+}a^{+}_{+}c^{0}_{+}$ & $Cm$ (8) & $a^{+}_{+}a^{+}_{+}c^{0}_{+}$ & $Cm$ (8) & 3.44 & 3.44 & 0.00 & 0.00 & 0.00 & 0.00 & 0.183 & 0.183 & 0.185 & 0.370 \\
11 & $a^{+}_{+}b^{+}_{+}c^{+}_{+}$ & $P1$ (1) & $a^{+}_{+}b^{+}_{+}c^{+}_{+}$ & $P1$ (1) & 4.26 & 2.41 & 1.07 & 0.00 & 0.00 & 0.00 & 0.184 & 0.187 & 0.191 & 0.392 \\
12 & $a^{0}_{+}b^{0}_{+}c^{+}_{+}$ & $P1$ (1) & $a^{0}_{+}a^{0}_{+}c^{+}_{+}$ & $Pc$ (7) & 0.00 & 0.00 & 5.27 & 0.00 & 0.00 & 0.00 & 0.184 & 0.190 & 0.198 & 0.410 \\
13 & $a^{0}_{+}a^{0}_{+}c^{+}_{+}$ & $Pc$ (7) & $a^{0}_{+}a^{0}_{+}c^{+}_{+}$ & $Pc$ (7) & 0.00 & 0.00 & 5.29 & 0.00 & 0.00 & 0.00 & 0.184 & 0.184 & 0.193 & 0.414 \\
14 & $a^{+}_{+}a^{+}_{+}c^{-}_{0}$ & $Aea2$ (41) & $a^{+}_{+}a^{+}_{+}c^{-}_{0}$ & $Aea2$ (41) & 3.25 & 3.25 & 0.00 & 0.00 & 0.00 & 2.46 & 0.189 & 0.189 & 0.000 & 3.492 \\
15 & $a^{0}_{+}b^{0}_{+}c^{0}_{0}$ & $Pm$ (6) & $a^{0}_{+}a^{0}_{+}c^{0}_{0}$ & $Amm2$ (38) & 0.00 & 0.00 & 0.00 & 0.00 & 0.00 & 0.00 & 0.194 & 0.200 & 0.000 & 4.454 \\
16 & $a^{0}_{+}a^{0}_{+}c^{0}_{0}$ & $Amm2$ (38) & $a^{0}_{+}a^{0}_{+}c^{0}_{0}$ & $Amm2$ (38) & 0.00 & 0.00 & 0.00 & 0.00 & 0.00 & 0.00 & 0.194 & 0.194 & 0.000 & 4.459 \\
17 & $a^{-}_{+}a^{-}_{+}c^{0}_{0}$ & $Imm2$ (44) & $a^{-}_{+}a^{-}_{+}c^{0}_{0}$ & $Imm2$ (44) & 0.00 & 0.00 & 0.00 & 4.22 & 4.22 & 0.00 & 0.207 & 0.207 & 0.000 & 4.533 \\
18 & $a^{-}_{+}b^{-}_{+}c^{0}_{0}$ & $Cm$ (8) & $a^{-}_{+}b^{-}_{+}c^{0}_{0}$ & $Cm$ (8) & 0.00 & 0.00 & 0.00 & 4.78 & 3.26 & 0.00 & 0.205 & 0.208 & 0.000 & 4.542 \\
19 & $a^{-}_{+}b^{-}_{+}c^{+}_{0}$ & $Pm$ (6) & $a^{-}_{+}b^{-}_{+}c^{+}_{0}$ & $Pm$ (6) & 0.00 & 0.00 & 1.27 & 4.71 & 3.25 & 0.00 & 0.204 & 0.209 & 0.000 & 4.574 \\
20 & $a^{-}_{+}a^{-}_{+}c^{+}_{0}$ & $Pmn2_{1}$ (31) & $a^{-}_{+}a^{-}_{+}c^{+}_{0}$ & $Pmn2_{1}$ (31) & 0.00 & 0.00 & 2.13 & 4.00 & 4.00 & 0.00 & 0.205 & 0.205 & 0.000 & 4.620 \\
21 & $a^{0}_{+}a^{0}_{+}c^{-}_{0}$ & $Ima2$ (46) & $a^{0}_{+}a^{0}_{+}c^{-}_{0}$ & $Ima2$ (46) & 0.00 & 0.00 & 0.00 & 0.00 & 0.00 & 2.86 & 0.189 & 0.189 & 0.000 & 4.628 \\
22 & $a^{-}_{+}a^{-}_{-}c^{0}_{0}$ & $Ima2$ (46) & $a^{-}_{+}a^{-}_{-}c^{0}_{0}$ & $Ima2$ (46) & 0.00 & 0.00 & 0.00 & 2.13 & 2.13 & 0.00 & 0.186 & -0.186 & 0.000 & 4.681 \\
23 & $a^{0}_{+}b^{0}_{+}c^{-}_{0}$ & $Cm$ (8) & $a^{0}_{+}a^{0}_{+}c^{-}_{0}$ & $Ima2$ (46) & 0.00 & 0.00 & 0.00 & 0.00 & 0.00 & 3.16 & 0.190 & 0.195 & 0.000 & 4.687 \\
24 & $a^{+}_{0}b^{+}_{+}c^{+}_{+}$ & $Cm$ (8) & $a^{+}_{0}b^{+}_{+}c^{+}_{+}$ & $Cm$ (8) & 2.65 & 1.77 & 0.78 & 0.00 & 0.00 & 0.00 & 0.000 & 0.189 & 0.193 & 4.688 \\
25 & $a^{+}_{+}a^{+}_{+}c^{0}_{0}$ & $Fmm2$ (42) & $a^{+}_{+}a^{+}_{+}c^{0}_{0}$ & $Fmm2$ (42) & 2.63 & 2.63 & 0.00 & 0.00 & 0.00 & 0.00 & 0.190 & 0.190 & 0.000 & 4.696 \\
26 & $a^{0}_{+}a^{0}_{+}c^{+}_{0}$ & $Pmc2_{1}$ (26) & $a^{0}_{+}a^{0}_{+}c^{+}_{0}$ & $Pmc2_{1}$ (26) & 0.00 & 0.00 & 3.33 & 0.00 & 0.00 & 0.00 & 0.188 & 0.188 & 0.000 & 4.717 \\
27 & $a^{0}_{+}b^{0}_{+}c^{+}_{0}$ & $Pm$ (6) & $a^{0}_{+}a^{0}_{+}c^{+}_{0}$ & $Pmc2_{1}$ (26) & 0.00 & 0.00 & 3.38 & 0.00 & 0.00 & 0.00 & 0.189 & 0.194 & 0.000 & 4.728 \\
28 & $a^{0}_{0}b^{0}_{+}c^{+}_{+}$ & $Cm$ (8) & $a^{0}_{0}b^{0}_{+}c^{+}_{+}$ & $Cm$ (8) & 0.00 & 0.00 & 4.23 & 0.00 & 0.00 & 0.00 & 0.000 & 0.189 & 0.199 & 4.771 \\
29 & $a^{-}_{-}a^{-}_{+}c^{+}_{0}$ & $Pmc2_{1}$ (26) & $a^{-}_{-}a^{-}_{+}c^{+}_{0}$ & $Pmc2_{1}$ (26) & 0.00 & 0.00 & 2.13 & 2.23 & 2.23 & 0.00 & -0.188 & 0.188 & 0.000 & 4.817 \\
30 & $a^{0}_{+}b^{+}_{+}c^{-}_{0}$ & $Cc$ (9) & $a^{0}_{+}b^{+}_{+}c^{-}_{0}$ & $Cc$ (9) & 0.00 & 3.89 & 0.00 & 0.00 & 0.00 & 2.24 & 0.189 & 0.199 & 0.000 & 4.847 \\
31 & $a^{-}_{0}b^{+}_{0}c^{0}_{+}$ & $Ama2$ (40) & $a^{-}_{0}b^{+}_{0}c^{0}_{+}$ & $Ama2$ (40) & 0.00 & 0.34 & 0.00 & 0.51 & 0.00 & 0.00 & 0.000 & 0.000 & 0.198 & 9.549 \\
32 & $a^{0}_{0}a^{0}_{0}c^{0}_{+}$ & $P4mm$ (99) & $a^{0}_{0}a^{0}_{0}c^{0}_{+}$ & $P4mm$ (99) & 0.00 & 0.00 & 0.00 & 0.00 & 0.00 & 0.00 & 0.000 & 0.000 & 0.203 & 9.567 \\
33 & $a^{+}_{0}a^{+}_{0}c^{0}_{+}$ & $I4mm$ (107) & $a^{+}_{0}a^{+}_{0}c^{0}_{+}$ & $I4mm$ (107) & 0.97 & 0.97 & 0.00 & 0.00 & 0.00 & 0.00 & 0.000 & 0.000 & 0.198 & 9.616 \\
34 & $a^{+}_{0}b^{+}_{0}c^{+}_{+}$ & $Imm2$ (44) & $a^{+}_{0}b^{+}_{0}c^{+}_{+}$ & $Imm2$ (44) & 1.50 & 0.84 & 0.51 & 0.00 & 0.00 & 0.00 & 0.000 & 0.000 & 0.198 & 9.677 \\
35 & $a^{+}_{0}a^{+}_{0}c^{-}_{+}$ & $P4_{2}mc$ (105) & $a^{+}_{0}a^{+}_{0}c^{-}_{+}$ & $P4_{2}mc$ (105) & 1.09 & 1.09 & 0.00 & 0.00 & 0.00 & 1.58 & 0.000 & 0.000 & 0.197 & 9.749 \\
36 & $a^{-}_{0}a^{-}_{0}c^{0}_{+}$ & $Ima2$ (46) & $a^{-}_{0}a^{-}_{0}c^{0}_{+}$ & $Ima2$ (46) & 0.00 & 0.00 & 0.00 & 1.68 & 1.68 & 0.00 & 0.000 & 0.000 & 0.200 & 9.770 \\
37 & $a^{+}_{0}b^{0}_{0}c^{0}_{+}$ & $Amm2$ (38) & $a^{+}_{0}b^{0}_{0}c^{0}_{+}$ & $Amm2$ (38) & 2.26 & 0.00 & 0.00 & 0.00 & 0.00 & 0.00 & 0.000 & 0.000 & 0.197 & 9.772 \\
38 & $a^{-}_{0}b^{0}_{0}c^{0}_{+}$ & $Fmm2$ (42) & $a^{-}_{0}b^{0}_{0}c^{0}_{+}$ & $Fmm2$ (42) & 0.00 & 0.00 & 0.00 & 2.42 & 0.00 & 0.00 & 0.000 & 0.000 & 0.200 & 9.778 \\
39 & $a^{-}_{0}a^{-}_{0}c^{+}_{+}$ & $Pna2_{1}$ (33) & $a^{-}_{0}a^{-}_{0}c^{+}_{+}$ & $Pna2_{1}$ (33) & 0.00 & 0.00 & 1.49 & 1.46 & 1.46 & 0.00 & 0.000 & 0.000 & 0.201 & 9.783 \\
40 & $a^{0}_{0}b^{-}_{0}c^{+}_{+}$ & $Cmc2_{1}$ (36) & $a^{0}_{0}b^{-}_{0}c^{+}_{+}$ & $Cmc2_{1}$ (36) & 0.00 & 0.00 & 1.62 & 0.00 & 2.00 & 0.00 & 0.000 & 0.000 & 0.201 & 9.784 \\
41 & $a^{-}_{0}b^{-}_{0}c^{0}_{+}$ & $C2$ (5) & $a^{-}_{0}b^{-}_{0}c^{0}_{+}$ & $C2$ (5) & 0.00 & 0.00 & 0.00 & 2.08 & 1.28 & 0.00 & 0.000 & 0.000 & 0.200 & 9.786 \\
42 & $a^{-}_{0}b^{-}_{0}c^{+}_{+}$ & $P2_{1}$ (4) & $a^{-}_{0}b^{-}_{0}c^{+}_{+}$ & $P2_{1}$ (4) & 0.00 & 0.00 & 0.87 & 2.05 & 1.28 & 0.00 & 0.000 & 0.000 & 0.206 & 9.806 \\
43 & $a^{0}_{0}b^{+}_{0}c^{-}_{+}$ & $Amm2$ (38) & $a^{0}_{0}b^{+}_{0}c^{-}_{+}$ & $Amm2$ (38) & 0.00 & 1.95 & 0.00 & 0.00 & 0.00 & 1.79 & 0.000 & 0.000 & 0.199 & 9.811 \\
44 & $a^{0}_{0}a^{0}_{0}c^{+}_{+}$ & $P4bm$ (100) & $a^{0}_{0}a^{0}_{0}c^{+}_{+}$ & $P4bm$ (100) & 0.00 & 0.00 & 3.01 & 0.00 & 0.00 & 0.00 & 0.000 & 0.000 & 0.202 & 9.834 \\
45 & $a^{0}_{0}a^{0}_{0}c^{-}_{+}$ & $I4cm$ (108) & $a^{0}_{0}a^{0}_{0}c^{-}_{+}$ & $I4cm$ (108) & 0.00 & 0.00 & 0.00 & 0.00 & 0.00 & 3.27 & 0.000 & 0.000 & 0.202 & 9.870 \\
46 & $a^{0}_{0}a^{0}_{0}a^{0}_{0}$ & $Pm\bar{3}m$ (221) & $a^{0}_{0}a^{0}_{0}a^{0}_{0}$ & $Pm\bar{3}m$ (221) & 0.00 & 0.00 & 0.00 & 0.00 & 0.00 & 0.00 & 0.000 & 0.000 & 0.000 & 15.759 \\
47 & $a^{+}_{0}a^{+}_{0}a^{+}_{0}$ & $Im\bar{3}$ (204) & $a^{+}_{0}a^{+}_{0}a^{+}_{0}$ & $Im\bar{3}$ (204) & 0.15 & 0.15 & 0.15 & 0.00 & 0.00 & 0.00 & 0.000 & 0.000 & 0.000 & 15.766 \\
48 & $a^{+}_{0}b^{-}_{0}b^{-}_{0}$ & $Pnma$ (62) & $a^{+}_{0}b^{-}_{0}b^{-}_{0}$ & $Pnma$ (62) & 0.23 & 0.00 & 0.00 & 0.00 & 0.19 & 0.19 & 0.000 & 0.000 & 0.000 & 15.771 \\
49 & $a^{0}_{0}b^{+}_{0}b^{+}_{0}$ & $I4/mmm$ (139) & $a^{0}_{0}b^{+}_{0}b^{+}_{0}$ & $I4/mmm$ (139) & 0.33 & 0.33 & 0.00 & 0.00 & 0.00 & 0.00 & 0.000 & 0.000 & 0.000 & 15.776 \\
50 & $a^{0}_{0}b^{-}_{0}b^{-}_{0}$ & $Imma$ (74) & $a^{0}_{0}b^{-}_{0}b^{-}_{0}$ & $Imma$ (74) & 0.00 & 0.00 & 0.00 & 0.34 & 0.34 & 0.00 & 0.000 & 0.000 & 0.000 & 15.781 \\
51 & $a^{0}_{0}a^{0}_{0}c^{+}_{0}$ & $P4/mbm$ (127) & $a^{0}_{0}a^{0}_{0}c^{+}_{0}$ & $P4/mbm$ (127) & 0.63 & 0.00 & 0.00 & 0.00 & 0.00 & 0.00 & 0.000 & 0.000 & 0.000 & 15.789 \\
52 & $a^{0}_{0}b^{+}_{0}c^{-}_{0}$ & $Cmcm$ (63) & $a^{0}_{0}b^{+}_{0}c^{-}_{0}$ & $Cmcm$ (63) & 0.40 & 0.00 & 0.00 & 0.00 & 0.28 & 0.00 & 0.000 & 0.000 & 0.000 & 15.795 \\
53 & $a^{+}_{0}b^{-}_{0}c^{-}_{0}$ & $P2_{1}/m$ (11) & $a^{+}_{0}b^{-}_{0}c^{-}_{0}$ & $P2_{1}/m$ (11) & 0.66 & 0.00 & 0.00 & 0.00 & 0.48 & 0.23 & 0.000 & 0.000 & 0.000 & 15.810 \\
54 & $a^{0}_{0}b^{-}_{0}c^{-}_{0}$ & $C2/m$ (12) & $a^{0}_{0}b^{-}_{0}c^{-}_{0}$ & $C2/m$ (12) & 0.00 & 0.00 & 0.00 & 0.77 & 0.45 & 0.00 & 0.000 & 0.000 & 0.000 & 15.816 \\
55 & $a^{+}_{0}a^{+}_{0}c^{-}_{0}$ & $P4_{2}/nmc$ (137) & $a^{+}_{0}a^{+}_{0}c^{-}_{0}$ & $P4_{2}/nmc$ (137) & 0.56 & 0.56 & 0.00 & 0.00 & 0.00 & 0.72 & 0.000 & 0.000 & 0.000 & 15.843 \\
56 & $a^{-}_{0}b^{-}_{0}b^{-}_{0}$ & $C2/c$ (15) & $a^{-}_{0}b^{-}_{0}b^{-}_{0}$ & $C2/c$ (15) & 0.00 & 0.00 & 0.00 & 1.00 & 0.50 & 0.50 & 0.000 & 0.000 & 0.000 & 15.861 \\
57 & $a^{0}_{0}a^{0}_{0}c^{-}_{0}$ & $I4/mcm$ (140) & $a^{0}_{0}a^{0}_{0}c^{-}_{0}$ & $I4/mcm$ (140) & 0.00 & 0.00 & 0.00 & 1.33 & 0.00 & 0.00 & 0.000 & 0.000 & 0.000 & 15.880 \\
58 & $a^{-}_{0}b^{-}_{0}c^{-}_{0}$ & $P\bar{1}$ (2) & $a^{-}_{0}b^{-}_{0}c^{-}_{0}$ & $P\bar{1}$ (2) & 0.00 & 0.00 & 0.00 & 1.17 & 0.69 & 0.32 & 0.000 & 0.000 & 0.000 & 15.895 \\
59 & $a^{-}_{0}a^{-}_{0}a^{-}_{0}$ & $R\bar{3}c$ (167) & $a^{-}_{0}a^{-}_{0}a^{-}_{0}$ & $R\bar{3}c$ (167) & 0.00 & 0.00 & 0.00 & 0.86 & 0.86 & 0.86 & 0.000 & 0.000 & 0.000 & 15.913 \\
60 & $a^{+}_{0}b^{+}_{0}c^{+}_{0}$ & $Immm$ (71) & $a^{+}_{0}b^{+}_{0}c^{+}_{0}$ & $Immm$ (71) & 1.31 & 0.67 & 0.27 & 0.00 & 0.00 & 0.00 & 0.000 & 0.000 & 0.000 & 15.919 \\
\bottomrule
\end{tabular}}
\sbox{\tabSbox}{\resizebox{\textwidth}{!}{\usebox{\tabSbox}}}%
\ifdim\dimexpr\ht\tabSbox+\dp\tabSbox\relax>0.9\textheight \sbox{\tabSbox}{\resizebox*{!}{0.9\textheight}{\usebox{\tabSbox}}}\fi
\usebox{\tabSbox}
\par\smallskip\raggedright $^{\dagger}$Corresponds to entry~59 of Stokes \textit{et al.}~\cite{stokes2002grouptheory}; the relaxed structure additionally has an out-of-phase tilt about $z$ ($R_z=-1.66^\circ$) coexisting with the in-phase tilt, which is compatible with the $Pc$ symmetry.
\end{table}
\FloatBarrier

\section{Simulation protocol}\label{sec:protocol_si}

\subsection{Convergence with respect to system size and heating rate}

\begin{figure}[!htbp]
    \centering
    \includegraphics[width=1\textwidth]{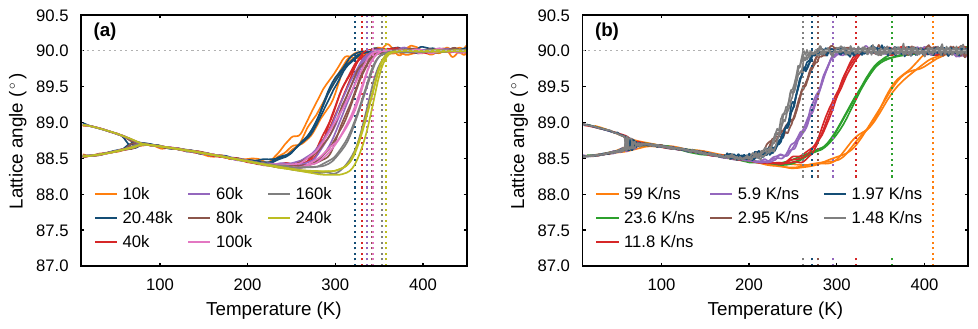}
    \caption{
    Unsmoothed lattice-angle traces underlying the transition-temperature extraction shown in Fig.~2(a,b) of the main text.
    (a) System-size series, at a fixed heating rate of \qty{11.8}{\kelvin\per\nano\second}.
    (b) Heating-rate series, at a fixed system size of 20,480 atoms.
    Dotted vertical lines mark the extracted transition temperature for each run.
    }
    \label{fig:convergence-raw}
\end{figure}

\autoref{fig:convergence-raw} shows the unsmoothed lattice-angle traces of the individual runs underlying Fig.~2(a,b) of the main text, before the smoothing and transition-temperature extraction described in the Methods section of the main text.

\FloatBarrier

\subsection{Starting structure}

\begin{figure}[!htbp]
    \centering
    \includegraphics[width=0.4\columnwidth]{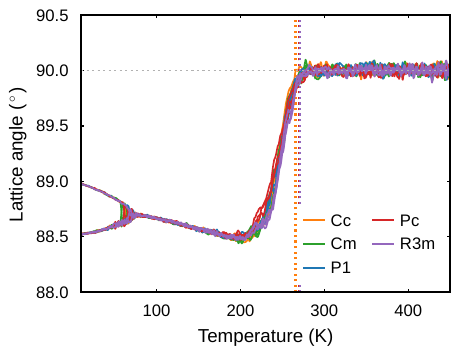}
    \caption{
    Lattice angles during heating simulations with the $\mathrm{PBE}_{\mathrm{full}}$ \gls{qnep} model starting from five near-degenerate low-energy structures ($Cc$, $Cm$, $P1$, $Pc$, $R3m$). Dotted vertical lines mark the transition temperature of each run.
    }
    \label{fig:ground-state}
\end{figure}

The heating simulations start from the $P1$ structure.
To assess the effect of the initial structure, we compared heating simulations starting from five near-degenerate low-energy structures: $Cc$, $Cm$, $P1$, $Pc$, and $R3m$ (\autoref{fig:ground-state}).
All yield similar transition temperatures (\qtyrange{266}{270}{\kelvin}), indicating little dependence on the starting structure.

\FloatBarrier

\subsection{Free energy calculations}

The free energies shown in Fig.~2(c) of the main text were obtained as follows.
The Helmholtz free energies of the cubic $Pm\bar{3}m$ and rhombohedral $R3m$ phases of \ce{CsGeBr3} were computed by thermodynamic integration (TI) from an Einstein crystal reference \cite{FreAstde16}, as implemented in \textsc{gpumd} \cite{XuBuPan25}.
The interpolated Hamiltonian is
\begin{align}
    H(\lambda) = (1-\lambda) H_\text{Ein} + \lambda H_\text{qNEP},
\end{align}
and the free-energy difference to the Einstein crystal is
\begin{align}
    F_\text{qNEP} - F_\text{Ein} =
    \int_0^1
    \left\langle
    \frac{\partial H(\lambda)}{\partial \lambda}
    \right\rangle_{\lambda}
    \mathrm{d}\lambda .
\end{align}
All simulations used a timestep of \qty{5}{\femto\second} and supercells of \num{20480} atoms ($16\times16\times16$ perovskite unit cells).

The TI runs were carried out at fixed volume, so the cell at each temperature was taken from an NPT heating run at zero pressure.
For each phase, the lattice parameters and cell angles were fitted linearly to temperature over the temperature range where that phase is stable.
This provides each phase with its own zero-pressure cell also at temperatures where it is metastable.

One snapshot per phase was taken from the heating run, at \qty{150}{\kelvin} for $R3m$ and \qty{400}{\kelvin} for $Pm\bar{3}m$, and rescaled to the fitted cell at each target temperature.
Each starting structure was first equilibrated for \qty{250}{\pico\second} using a Langevin thermostat.
Switching used a spring constant of \qty{4}{\electronvolt\per\angstrom\squared} for all species, \qty{250}{\pico\second} of equilibration followed by \qty{250}{\pico\second} of switching in each direction.
The free energy was averaged over eight independent runs at each temperature. Free energies were computed at 15 temperatures between 100 and \qty{450}{\kelvin} in steps of \qty{25}{\kelvin}, and for each phase fitted to $F(T)=a+bT+cT\ln T+dT^2$; the transition temperature in Fig.~2(c) of the main text is the crossing of the two fits.

\section{Finite-temperature structure}\label{sec:finiteT_si}

\subsection{Local and long-range Ge off-centering}

\begin{figure}[!htbp]
    \centering
    \includegraphics{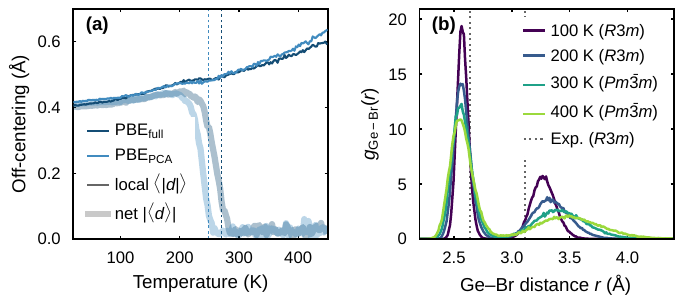}
    \caption{Local and long-range Ge off-centering during heating with the $\mathrm{PBE}_{\mathrm{full}}$ and $\mathrm{PBE}_{\mathrm{PCA}}$ \gls{qnep} models. (a) Mean magnitude of the local Ge displacement $\langle|\mathbf{d}_i|\rangle$ (thin lines) and magnitude of the net displacement $|\langle\mathbf{d}_i\rangle|$ (thick, transparent lines). Dotted vertical lines mark the $R3m \rightarrow Pm\bar{3}m$ transition temperatures. (b) Ge--Br radial distribution function for $\mathrm{PBE}_{\mathrm{full}}$ at 100 and \qty{200}{\kelvin} ($R3m$) and 300 and \qty{400}{\kelvin} ($Pm\bar{3}m$), each averaged over five consecutive snapshots. Dotted grey lines mark the experimental short and long Ge--Br bond lengths of $R3m$ at room temperature \cite{thiele1987kristallstrukturen}.}
    \label{fig:local-offcentering}
\end{figure}

To distinguish the local Ge off-centering from its long-range order, we computed the displacement $\mathbf{d}_i$ for every Ge atom in the $\mathrm{PBE}_{\mathrm{full}}$ and $\mathrm{PBE}_{\mathrm{PCA}}$ \gls{qnep} heating trajectories (\autoref{fig:local-offcentering}).
Above $T_c$, the net displacement $|\langle\mathbf{d}_i\rangle|$ vanishes, whereas the local displacement $\langle|\mathbf{d}_i|\rangle$ remains at about \qty{0.5}{\angstrom}. This is the magnitude of the full displacement vector and includes thermal fluctuations, so it exceeds both the \qty{0}{\kelvin} value of \qty{0.38}{\angstrom} and the single-axis components of about \qtyrange{0.2}{0.3}{\angstrom} shown in Fig.~3(f) of the main text.
The Ge--Br radial distribution function retains a short-bond peak near \qty{2.56}{\angstrom} in the cubic phase, consistent with persistent local off-centering (\autoref{fig:local-offcentering}b).
At \qty{100}{\kelvin}, the simulated short and long Ge--Br bond lengths are 2.56 and \qty{3.27}{\angstrom}, compared with experimental values of 2.63 and \qty{3.12}{\angstrom} for $R3m$ at room temperature \cite{thiele1987kristallstrukturen}.

\FloatBarrier

\subsection{Tilt and off-centering for PBE$_{\mathrm{PCA}}$}

\begin{figure}[!htbp]
    \centering
    \includegraphics[width=0.8\columnwidth]{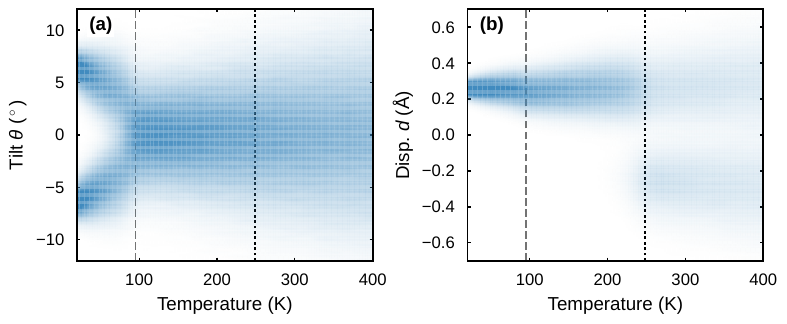}
    \caption{
    (a) Octahedral tilt angle $\theta$ and (b) Ge off-centering displacement $d$ as a function of temperature for $\mathrm{PBE}_{\mathrm{PCA}}$, starting from the $P1$ structure (the corresponding $\mathrm{PBE}_{\mathrm{full}}$ panels are shown in Fig.~3(e,f) of the main text).
    The dashed vertical line marks the merging of the two tilt branches ($P1\rightarrow R3m$), and the dotted vertical line marks the transition to $Pm\bar{3}m$ (\qty{248}{\kelvin}).
    }
    \label{fig:tilt-polar-decomposition}
\end{figure}

\autoref{fig:tilt-polar-decomposition} shows the octahedral tilt angle and the Ge off-centering for the PBE$_{\mathrm{PCA}}$ model.
As for PBE$_{\mathrm{full}}$, the octahedral tilting disappears first, near \qty{90}{\kelvin}, followed by the loss of long-range Ge off-centering at \qty{248}{\kelvin}. This produces an intermediate $R3m$-like phase before the transition to cubic $Pm\bar{3}m$.

\FloatBarrier

\subsection{Lattice constant during heating}
\begin{figure}[!htbp]
    \centering
    \includegraphics[width=0.4\columnwidth]{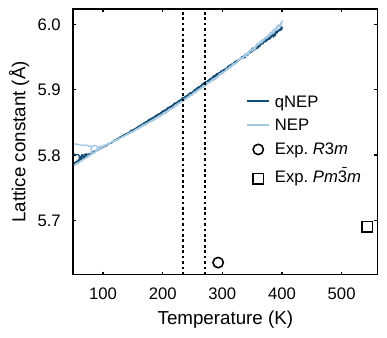}
    \caption{Pseudocubic lattice constant during heating with the $\mathrm{PBE}_{\mathrm{full}}$ \gls{nep} and \gls{qnep} models. Vertical dotted lines mark the transition temperatures obtained from the lattice angles [Fig.~3(b) of the main text]. Open symbols are experimental lattice constants of $R3m$ at \qty{293}{\kelvin} (circle) and cubic $Pm\bar{3}m$ at \qty{543}{\kelvin} (square) \cite{thiele1987kristallstrukturen}.}
    \label{fig:lattice_constant}
\end{figure}

We also tracked the pseudocubic lattice constant along the $\mathrm{PBE}_{\mathrm{full}}$ heating trajectories (\autoref{fig:lattice_constant}). At room temperature, the lattice constant is about \qty{5}{\percent} larger than experiment \cite{thiele1987kristallstrukturen}: about \qty{2}{\percent} reflects the overestimated PBE equilibrium volume, consistent with the static PBE lattice parameter reported in Ref.~\cite{eggestad2026domain}, and the remainder a larger thermal expansion than observed experimentally.

\FloatBarrier

\subsection{Tilt and off-centering during cooling}
\begin{figure}[!htbp]
    \centering
    \includegraphics[width=0.8\columnwidth]{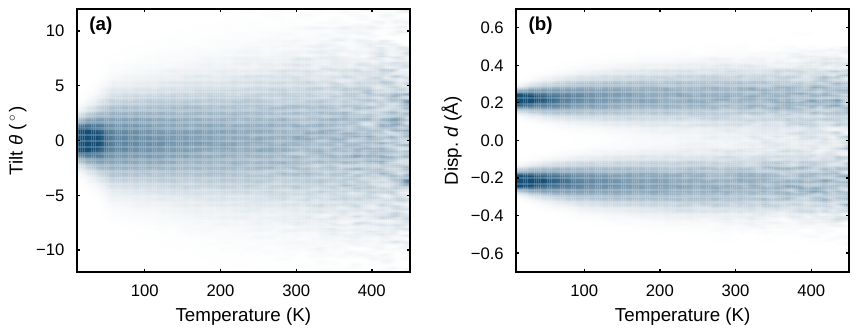}
    \caption{(a) Octahedral tilt angle $\theta$ and (b) Ge off-centering displacement $d$ during cooling with the $\mathrm{PBE}_{\mathrm{full}}$ \gls{qnep} model, shown as probability distributions over all octahedra at each temperature. The tilt axis and each Ge's off-centering axis are taken from the lowest-temperature frame of the corresponding heating run.}
    \label{fig:tilt-polar-cooling}
\end{figure}

The tilt and off-centering analysis of Fig.~3(e,f) of the main text was also applied to the $\mathrm{PBE}_{\mathrm{full}}$ \gls{qnep} cooling trajectory (\autoref{fig:tilt-polar-cooling}).
Down to the lowest temperature, the tilt distribution stays centered at zero, and the Ge displacements remain split into two equally populated branches at about $\pm\qty{0.2}{\angstrom}$: the Ge atoms are locally off-centered, but neither long-range polar order nor tilt order develops.
The system therefore remains trapped in a cubic-like state on cooling, as discussed in the main text.

\FloatBarrier

\section{Training-to-training stochasticity}\label{sec:retrain_si}

\begin{figure}[!htbp]
    \centering
    \includegraphics[width=0.9\columnwidth]{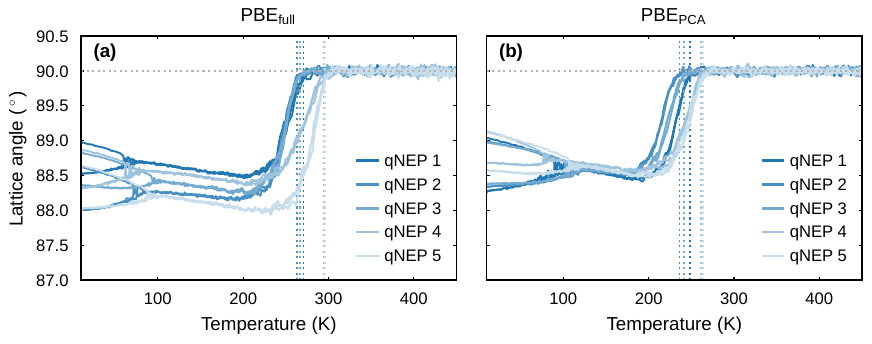}
    \caption{Lattice angles during heating for five independently trained \gls{qnep} models of the same training data set, for (a) $\mathrm{PBE}_{\mathrm{full}}$ (849 structures) and (b) $\mathrm{PBE}_{\mathrm{PCA}}$ (90 structures). \gls{qnep} 1 is the model used in the main text. Dotted vertical lines mark the extracted transition temperatures.}
    \label{fig:retrain-stochasticity}
\end{figure}

To test whether the difference between $\mathrm{PBE}_{\mathrm{full}}$ and $\mathrm{PBE}_{\mathrm{PCA}}$ could arise from training stochasticity rather than from the reduced training set, we retrained each model five times with the same \gls{dft} reference data and training procedure but different random initializations, and repeated the heating simulation from the $P1$ structure for each model (\autoref{fig:retrain-stochasticity} and \autoref{tab:retrain_si}).
The transition temperatures span \qtyrange{263}{296}{\kelvin} (mean \qty{278}{\kelvin}) for $\mathrm{PBE}_{\mathrm{full}}$ and \qtyrange{236}{264}{\kelvin} (mean \qty{250}{\kelvin}) for $\mathrm{PBE}_{\mathrm{PCA}}$.
The two distributions overlap only marginally, showing that the reduced training set systematically lowers the transition temperature by about \qty{28}{\kelvin}, in addition to a training-to-training spread of about \qty{30}{\kelvin} for each data set.

\begin{table*}[!htbp]
\centering
\caption{Transition temperatures (K) from five independently trained \gls{qnep} models for each training set, using the same \gls{dft} reference data and starting from the $P1$ structure.}
\label{tab:retrain_si}
\setlength{\tabcolsep}{14pt}
\renewcommand{\arraystretch}{1.15}
\begin{tabular}{lcc}
\toprule
Model & $\mathrm{PBE}_{\mathrm{full}}$ (849 structures) & $\mathrm{PBE}_{\mathrm{PCA}}$ (90 structures) \\
\midrule
\gls{qnep} 1 & 270 & 248 \\
\gls{qnep} 2 & 263 & 236 \\
\gls{qnep} 3 & 267 & 241 \\
\gls{qnep} 4 & 294 & 261 \\
\gls{qnep} 5 & 296 & 264 \\
\midrule
Mean   & 278 & 250 \\
\bottomrule
\end{tabular}
\end{table*}
\FloatBarrier

\section{Ge off-centering and orbital character from DFT}
\label{sec:lonepair_si}

The structural and electronic indicators of Ge off-centering discussed in the main text were obtained from the relaxed 40-atom $Pm\bar{3}m$ and $R3m$ structures of Table~I of the main text.
The Ge displacement $d$ is the distance between each Ge atom and the centroid of its six nearest Br neighbors, averaged over all Ge atoms; the three short and three long Ge--Br bonds are averaged in the same way (\autoref{tab:ge_geometry_si}).
The displacement varies by less than \qty{0.02}{\angstrom} between functionals, whereas the energy gain of $R3m$ relative to $Pm\bar{3}m$ increases by more than a factor of two.

\begin{table}[!htbp]
\centering
\caption{
    Ge off-centering in the relaxed $R3m$ structures: Ge displacement $d$, mean short and long Ge--Br bond lengths, and the Ge--Br bond length in $Pm\bar{3}m$ for the same functional (all in \AA), the volumes of the relaxed $R3m$ and $Pm\bar{3}m$ structures (\AA$^3$ per formula unit), and the energy of $R3m$ relative to $Pm\bar{3}m$, $\Delta E$ (meV/atom, as in Table~I of the main text).
    }
\label{tab:ge_geometry_si}
\setlength{\tabcolsep}{8pt}
\renewcommand{\arraystretch}{1.15}
\begin{tabular}{lccccccc}
\toprule
Functional & $d$ & short & long & $Pm\bar{3}m$ & $V_{R3m}$ & $V_{Pm\bar{3}m}$ & $\Delta E$ \\
\midrule
PBE         & 0.387 & 2.575 & 3.204 & 2.805 & 190.6 & 176.5 & $-15.6$ \\
r$^2$SCAN   & 0.378 & 2.540 & 3.162 & 2.771 & 183.2 & 170.2 & $-20.8$ \\
r$^2$SCAN0  & 0.388 & 2.515 & 3.193 & 2.762 & 183.9 & 168.6 & $-30.6$ \\
r$^2$SCAN50 & 0.394 & 2.495 & 3.214 & 2.758 & 184.1 & 167.9 & $-39.9$ \\
\bottomrule
\end{tabular}
\end{table}

To characterize the electronic states near the valence-band edge, we performed self-consistent static calculations with PBE and r$^2$SCAN50 on the same $Pm\bar{3}m$ and $R3m$ structures.
The orbital character of the highest occupied state at $\Gamma$ was obtained by projecting it onto atom-centered spherical harmonics within the PAW spheres and summing over all Ge atoms (\autoref{tab:ge_vbm_si}).
In $Pm\bar{3}m$, this state has Ge 4$s$ but no Ge 4$p$ character, as required by inversion symmetry.
In $R3m$, Ge 4$p$ character is admixed for both functionals, as expected for a stereochemically active lone pair.
The larger Ge 4$p$ weight for r$^2$SCAN50 reflects its own relaxed geometry, with shorter short Ge--Br bonds (\autoref{tab:ge_geometry_si}); at identical geometry, the functionals give nearly the same electron distribution (\autoref{sec:fixedpath_si}).
The projected weights depend on the PAW sphere radii and are therefore used only for comparison between phases and functionals.

\begin{table}[!htbp]
\centering
\caption{
    Ge 4$s$ and Ge 4$p$ weights of the highest occupied state at $\Gamma$, summed over all Ge atoms.
    }
\label{tab:ge_vbm_si}
\setlength{\tabcolsep}{12pt}
\renewcommand{\arraystretch}{1.15}
\begin{tabular}{llcc}
\toprule
Functional & Phase & Ge 4$s$ & Ge 4$p$ \\
\midrule
PBE         & $Pm\bar{3}m$ & 0.296 & 0.000 \\
            & $R3m$        & 0.256 & 0.048 \\
\midrule
r$^2$SCAN50 & $Pm\bar{3}m$ & 0.344 & 0.000 \\
            & $R3m$        & 0.248 & 0.120 \\
\bottomrule
\end{tabular}
\end{table}
\FloatBarrier

\section{Electronic structure at fixed geometry}
\label{sec:fixedpath_si}

All four functionals were evaluated for the same structures: a linear path in a five-atom cell from the ideal cubic structure ($\lambda=0$) to the r$^2$SCAN-relaxed $R3m$ structure of Table~I of the main text ($\lambda=1$, reduced to five atoms; $d=\qty{0.378}{\angstrom}$, \autoref{tab:ge_geometry_si}), with cell vectors and the fractional coordinates of all atoms interpolated together and not relaxed, at its volume of \qty{183.2}{\cubic\angstrom} per formula unit and $\lambda=0$, 0.25, 0.5, 0.75, and 1.
The r$^2$SCAN structure was chosen because its volume is close to experiment (about \qty{180}{\cubic\angstrom} per formula unit \cite{thiele1987kristallstrukturen}), whereas the PBE volume (\qty{190.6}{\cubic\angstrom} per formula unit, \autoref{tab:ge_geometry_si}) is about 4\% larger than the r$^2$SCAN volume and 7\% larger than experiment.
We used the PAW datasets and plane-wave cutoff of the main calculations, a $\Gamma$-centered $8\times8\times8$ $k$-point mesh, identical FFT grids for all functionals, Gaussian smearing of \qty{0.01}{\electronvolt}, and an electronic convergence threshold of \qty{e-7}{\electronvolt}.
The lone-pair density in Fig.~4(c) of the main text is the r$^2$SCAN50 density of the highest occupied band summed over all $k$-points.

To separate differences in the electron distribution from differences in the energy assigned to it \cite{kim2013understanding}, each functional was also evaluated non-self-consistently on the converged PBE orbitals, taking the energy of the first electronic step of a direct minimization started from the PBE wave functions.
r$^2$SCAN, r$^2$SCAN0, and r$^2$SCAN50 evaluated on the PBE orbitals recover 94\%, 99\%, and 106\% of the difference between their own energy gain at $\lambda=1$ and that of PBE (\autoref{tab:fixedpath_si}).

\begin{table}[!htbp]
\centering
\caption{
    Energy gained along the fixed-volume path, $E(\lambda=0)-E(\lambda=1)$, in meV/atom, evaluated self-consistently and on the PBE orbitals.
    }
\label{tab:fixedpath_si}
\setlength{\tabcolsep}{14pt}
\renewcommand{\arraystretch}{1.15}
\begin{tabular}{lcc}
\toprule
Functional & self-consistent & PBE orbitals \\
\midrule
PBE         & 15.2  & 15.2  \\
r$^2$SCAN   & 34.9 & 33.6 \\
r$^2$SCAN0  & 46.8 & 46.4 \\
r$^2$SCAN50 & 56.5 & 59.1 \\
\bottomrule
\end{tabular}
\end{table}
\FloatBarrier

\begin{figure}[!htbp]
    \centering
    \includegraphics[width=\textwidth]{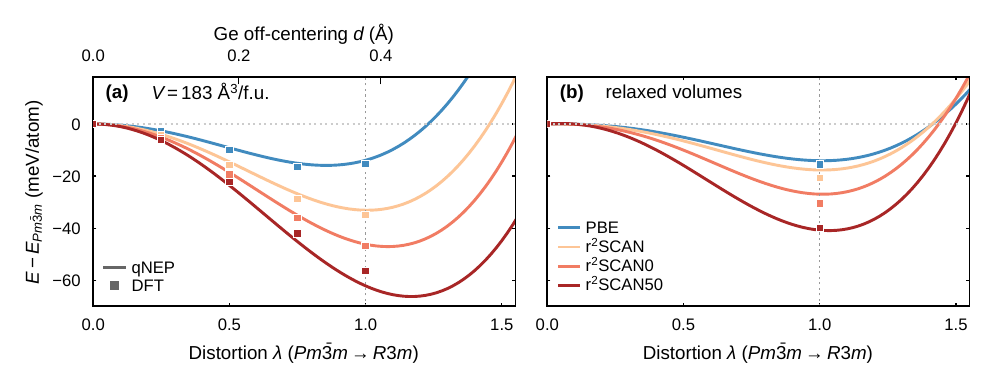}
    \caption{Energy along a linear path from $Pm\bar{3}m$ ($\lambda=0$) to $R3m$ ($\lambda=1$, dotted lines) and beyond for all four functionals, from the \gls{qnep} models (lines) and \gls{dft} (squares); all energies are single-point calculations on the interpolated structures, without relaxation. (a) Path to the r$^2$SCAN-relaxed $R3m$ structure at a fixed volume of \qty{183.2}{\cubic\angstrom} per formula unit, with the rhombohedral cell shape interpolated together with the atomic positions, as in Fig.~4(d) of the main text; the top axis gives the corresponding Ge off-centering $d$. (b) Path between the relaxed $Pm\bar{3}m$ and $R3m$ structures of each functional, with cell shape, volume, and atomic positions interpolated together; the squares at $\lambda=1$ are the \gls{dft} energies of Table~I of the main text.}
    \label{fig:lambda_path_si}
\end{figure}

The energies along the path for all four functionals are shown in \autoref{fig:lambda_path_si}, for the fixed volume (a) and for the path between the relaxed $Pm\bar{3}m$ and $R3m$ structures of each functional at its own volume (b), which connects to the energies of Table~I of the main text.
At the fixed volume, the \gls{qnep} minimum moves from $\lambda=0.86$ for PBE to $\lambda=1.16$ for r$^2$SCAN50, whereas at the relaxed volumes it lies at $\lambda=1.00$--1.04 for all four functionals.

\FloatBarrier
\bibliography{references}